\documentclass[11pt,a4paper]{article}
\usepackage[T1]{fontenc}
\usepackage[utf8]{inputenc}
\usepackage[textwidth=155mm,textheight=237mm,top=28mm,headheight=15pt,headsep=14pt,footskip=25pt]{geometry}
\usepackage{amsmath,amssymb,amsthm,mathtools}
\usepackage{newtxtext,newtxmath}
\usepackage{booktabs,tabularx,longtable,array,graphicx,xcolor,microtype}
\usepackage{fancyhdr}
\usepackage[font=small,labelfont=bf,labelsep=period,hypcap=false]{caption}
\usepackage{hyperref}
\definecolor{linkink}{HTML}{005B63}
\definecolor{folio}{HTML}{344C59}
\hypersetup{pdftitle={Magnetic response of weakly coupled near-critical Ising planes},pdfauthor={Zhongpu Qiu, Yuan Jiang, Jiazhen Liu},colorlinks=true,linkcolor=linkink,
  citecolor=linkink,urlcolor=linkink,bookmarksnumbered=true,pdfdisplaydoctitle=true}
\allowdisplaybreaks[1]
\title{\vspace{-2.9em}\bfseries Magnetic response of weakly coupled\\[2pt]near-critical Ising planes}
\author{%
  \begin{minipage}{.96\textwidth}
  \centering
  Zhongpu Qiu\(^{1,2,\ast}\)\qquad Yuan Jiang\(^{1}\)\qquad Jiazhen Liu\(^{3,\ast}\)\\[6pt]
  \small
  \textsuperscript{1}\,School of Systems Science, Beijing Normal University, Beijing 100875, China\\
  \textsuperscript{2}\,Shanghai Artificial Intelligence Laboratory, Shanghai 200232, China\\
  \textsuperscript{3}\,Research Institute of Intelligent Complex Systems, Fudan University, Shanghai 200433, China\\[3pt]
  \(^{\ast}\)\,\textit{Corresponding authors:}
  \href{mailto:slszqzp@outlook.com}{slszqzp@outlook.com} (Z.~Qiu)\quad
  \href{mailto:liujiazhen@fudan.edu.cn}{liujiazhen@fudan.edu.cn} (J.~Liu)
  \end{minipage}}
\date{\small 30 December 2026}
\begin{document}
\maketitle
\thispagestyle{empty}
\enlargethispage{24pt}
\vspace{-2.0em}
\pdfbookmark[1]{Abstract}{abstract}
\begin{abstract}
When weak bonds join nearly critical Ising planes, does the limiting pressure still
describe the magnetic response at zero field? We study an infinite stack of square
planes approaching criticality from the disordered side. We prove locally uniform convergence
of the rescaled pressure in a window of interplane couplings that extends strictly
beyond the single-plane susceptibility criterion. Below the upper endpoint, the
first two field derivatives converge locally uniformly even as the field passes
through zero. The curvature there equals the limit of the rescaled lattice
susceptibility. At the endpoint we prove convergence of the derivatives for
nonzero fields. The key
step is to isolate the contribution of correlations that return to their starting
plane. A planar four-spin estimate then allows us to restart the comparison at a
positive coupling. We also obtain a cubic pressure coefficient on the ordered
side at zero field. The extension to the full three-variable range remains conditional.
\end{abstract}

\begingroup\small\noindent\textbf{Keywords.} Ising model; dimensional crossover; magnetic equation of state; susceptibility; Lee--Yang theorem.\par
\par\endgroup

\section*{Introduction}
\addcontentsline{toc}{section}{Introduction}

Apply a weak uniform magnetic field to a stack of Ising planes. The slope of the
pressure as a function of the field gives the magnetization. Its curvature gives
the differential susceptibility. Even very accurate knowledge of the pressure
can leave its curvature near zero field undetermined. Our question is whether the
pressure obtained in the crossover limit retains this information.

We start with square planes just on the disordered side of their own transition.
As the temperature approaches the planar critical temperature, we weaken both the
vertical bonds and the field. They probe different observables: the field couples
to a single spin, while a vertical bond couples to a product of spins in adjacent
planes. Figure~\ref{fig:sources} shows why both kinds of terms enter the pressure.

\begin{center}
\begin{minipage}{\linewidth}
\centering
\includegraphics[width=.955\linewidth]{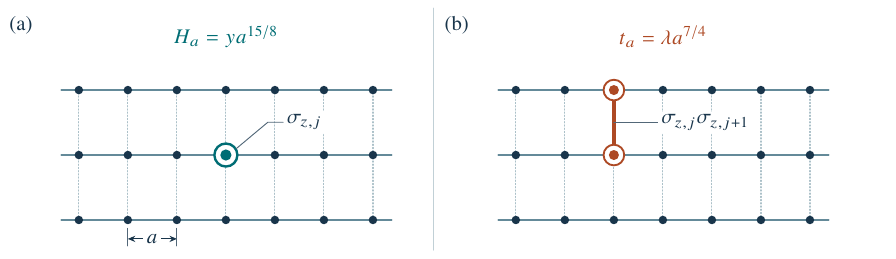}
\captionof{figure}{\textbf{Two ways of perturbing the stack.} Each row represents a section of a
square plane. (a) The field weights single spins. (b) A vertical bond weights a
product of spins at the same horizontal position. One term of each sum is marked.
Only the in-plane spacing \(a\) is rescaled; the layer index stays discrete.}
\label{fig:sources}
\end{minipage}
\end{center}

\clearpage
\noindent\textbf{Reading the crossover window.}
To isolate the effect of the field and the vertical bonds we subtract the pressure
of independent, zero-field planes \emph{at the same temperature}. This removes
the singular temperature dependence already present in a single plane. The parameter \(x<0\) specifies the thermal displacement of an isolated plane,
\(\lambda\) the strength of the vertical coupling and \(y\) the magnetic field,
all in the units of~(1). Write \(C_x\) for the integrated two-point function of the
disordered plane. The natural first comparison starts with independent layers.
Each layer has two neighbours, and the resulting susceptibility estimate is useful
while \(2\lambda C_x<1\). What happens at equality? As we approach it, the upper bound in~(4)
diverges but the limiting susceptibility stays finite.
Theorem~2.4 extends this conclusion to \(2\lambda C_x<r_\chi\) for some
\(r_\chi>1\) independent of \(x<0\).

\begin{center}
\begin{minipage}{\linewidth}
\centering
\includegraphics[width=.955\linewidth]{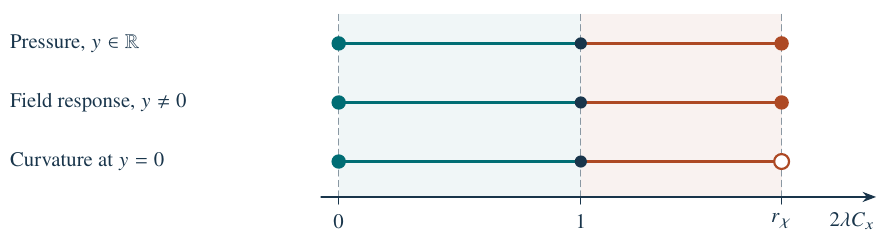}
\captionof{figure}{\textbf{Convergence for \(x<0\) in Theorems~2.3 and~2.4.}
Filled endpoints are included. At \(2\lambda C_x=r_\chi\) the pressure and nonzero-field
conclusions extend to the endpoint; the zero-field curvature statement uses a strict
inequality. The mark at \(1\) denotes the earlier sufficient criterion. The spacing is schematic.}
\label{fig:window}
\end{minipage}
\end{center}

\begin{figure}[htbp]
\centering
\includegraphics[width=.955\linewidth]{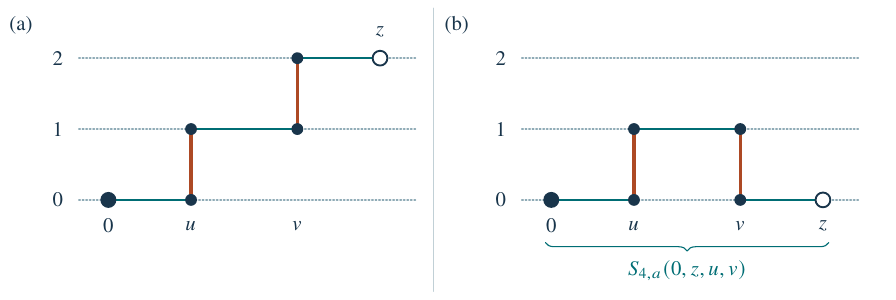}
\caption{\textbf{Two vertical steps in the quadratic response.} (a) The endpoint lies two
layers above the source. (b) Both bonds cross the same interface, so that the
source plane contains four marked spins. Their joint moment enters~(A.1f).
The reflected choices below the source are omitted. Horizontal lines indicate the
positions of the marks, not a factorization of the four-spin moment.}
\label{fig:paths}
\end{figure}

\noindent\textbf{How to go beyond the first comparison.}
At second order in the interplane coupling, two vertical steps can reach a new
plane or return to the original one (Figure~\ref{fig:paths}). In the latter case four spins lie in one
plane. Keeping their joint correlation gives a strict gap from the upper bound
obtained by using pairs alone. Proposition~A.1 identifies the quadratic term, and
the proof of Theorem~2.4 turns this gap into a larger interval by restarting the
comparison at a small positive coupling. The endpoint in Figure~\ref{fig:window}
marks the reach of this estimate, not a proposed phase boundary.

\medskip
\noindent\textbf{Related results.}
In the notation of~(1), Shmalo's pressure theorem covers \(x\ge0\) for square
planes~\cite[Theorem~2]{ShmaloPressure}. His later work gives two-sided bounds on
the critical shift and joint field limits at planar criticality~\cite[Theorems~1
and~12]{ShmaloLayers}. Xu studies unequal bilayers~\cite{XuBilayer} and extends
the analysis to finite graphs and periodic arrays of planes. For the infinite
stack, Xu's Theorem~1.2~\cite{XuPlanes} gives pressure convergence, identifies
the zero-field curvature and the limiting threshold, and improves strictly on
the single-plane criterion. Both approaches use a four-spin deficit. Xu applies
it to a local patch of two planes~\cite[Section~9.1]{XuPlanes}; here the integral
in~(27) measures the gap in the quadratic coefficient of the susceptibility.
Related work treats Lee--Yang zeros and transverse energy~\cite{XuZeros,XuEnergy}.

Here we give a direct expansion about independent planes with a uniform remainder,
and control the differential susceptibility as the field passes through zero.
One way to estimate the zero-field susceptibility is to divide the magnetization
by a small applied field. Estimates~(5a)--(5b) compare this quotient with the
zero-field value and control the second derivative itself at small fields, before
the mesh tends to zero. The supplement addresses a different question, the cubic
pressure response of ordered planes at zero field.

\medskip
\noindent\textbf{Relation to the companion paper.}
The companion paper~\cite{QiuPressure} fixes the planar couplings on the rectangular
critical curve and finds the zero-field pressure law. Here the planes are square,
and temperature and field vary with the interplane coupling. Section~1 states the results. Readers interested in the disordered-side theorems
can then go directly to Section~6, which uses the planar input of Section~2 but
does not rely on Conditional Theorem~1, the proposed full-range extension. The earlier manuscript and supporting files for
this paper were archived on 16 December 2026~\cite{QiuResponse}.

\clearpage

\pdfbookmark[1]{Claim-status declaration}{claims}
\section*{Claim-status declaration}

Theorem~2 identifies the zero-field susceptibility in a sufficient disordered region.
Theorem~2.3 extends the pressure and the nonzero-field response to its boundary.
Theorem~2.4 proves finite zero-field curvature on and strictly past that surface.
Propositions~A and A.1 give its first and second susceptibility responses to the interplane
coupling at decoupling. The supplement proves Proposition~B along the ordered
square-lattice thermal path at zero field. Conditional Theorem~1 states the proposed
extension to the full parameter range.

\begingroup
\fontsize{9.5}{11.2}\selectfont
\setlength{\tabcolsep}{5pt}
\setlength{\LTpre}{.75\baselineskip}
\setlength{\LTpost}{.75\baselineskip}
\begin{longtable}{@{}
  >{\raggedright\arraybackslash}p{\dimexpr.31\linewidth-\tabcolsep\relax}
  >{\raggedright\arraybackslash}p{\dimexpr.23\linewidth-2\tabcolsep\relax}
  >{\raggedright\arraybackslash}p{\dimexpr.46\linewidth-\tabcolsep\relax}
  @{}}
\toprule
\textbf{Component} & \textbf{Status} & \textbf{Scope} \\
\midrule
\endhead
\bottomrule
\endfoot
  Thermodynamic pressure at fixed mesh, same-temperature subtraction, joint convexity in
  \((\lambda,y)\) at fixed \(x\), and field symmetry
  & Proved
  & The finite-range thermodynamic limit transfers the finite-volume inequalities \\
\addlinespace[4pt]
  Planar two-point scaling, correlation length and tails, disordered full-plane multipoint
  branch
  & External theorems
  & Section~2 fixes the mesh, mass signs, spin graph and boundary convention \\
\addlinespace[4pt]
  \textbf{Proposition~A}, joint disordered-side magnetic response
  & Proved from planar theorems and lattice inequalities
  & Uniform \(O_x(\lambda^2)\) remainder for the full lattice and exponential endpoint
  tightness in the strict sufficient region \\
\addlinespace[4pt]
  \textbf{Proposition~A.1}, quadratic susceptibility response
  & Proved for each fixed \(x<0\) at zero field
  & Uniform lattice remainder in~(A.1b), joint limit in~(A.1c) and continuum integral
  in~(A.1a) \\
\addlinespace[4pt]
  \textbf{Theorem~2}, disordered-region pressure and curvature
  & Proved from planar theorems and lattice inequalities
  & For every fixed \(x<0,\ \lambda\ge0,\ 2\lambda C_x<1\) and real \(y\), the full
  pressure sequence converges. Its zero-field curvature identifies the scaled lattice
  susceptibility \\
\addlinespace[4pt]
  \textbf{Corollary~2.2}, differential magnetic susceptibility
  & Proved in the same disordered region
  & Compact-uniform convergence of the second field derivative through zero, with the error
  in~(5b) uniform at small mesh \\
\addlinespace[4pt]
  \textbf{Theorem~2.3}, pressure through the boundary \(2\lambda C_x=1\)
  & Proved for \(x<0\)
  & Compact-uniform pressure and weighted homogeneity on the closed strip, joint convexity
  in \((\lambda,y)\) at fixed \(x\), holomorphy in the field on each open half-plane \\
\addlinespace[4pt]
  \textbf{Theorem~2.4}, improved susceptibility criterion
  & Proved for \(x<0\)
  & A mesh-independent \(r_\chi>1\) gives compact-uniform pressure curvature for
  \(2\lambda C_x<r_\chi\) and a lower bound for the anisotropic critical curve as
  \(K\uparrow K_{\rm sq}\) \\
\addlinespace[4pt]
  \textbf{Proposition~B} and \textbf{Corollary~B.1}, cubic interplane response and bounds
  in terms of the planar susceptibility ratio
  & Proved at zero field
  & Equal planar couplings \(K_{\rm sq}+xa\), \(x>0\). A certified \(v_3\ge3\) would imply
  \(I_3<0\). The sign and nonvanishing remain open \\
\addlinespace[4pt]
  \textbf{Conditional Theorem~1}, the full three-variable pressure
  & Conditional
  & Source domination, the horizontal boundary comparison, uniform area and height errors,
  and the thermal continuity comparison remain to be checked \\
\addlinespace[4pt]
  Enumeration programs
  & Finite checks
  & Nine programs check the main sections, including the fourth-cumulant and correlation
  estimates for the enlarged region. Two further programs check the cubic identities in the
  supplement \\
\end{longtable}
\endgroup

The scaling path describes dimensional crossover at decoupled critical planes. The
isotropic bulk free energy, the exact three-dimensional critical point and general
integrability remain open in this work.

\clearpage
\section{Model and results}

Write a site as \(v=(z,j)\in\mathbb Z^2\times\mathbb Z\). In a finite box \(\Lambda\), the
weight of a spin configuration is
\[
  \exp\!\left(K\sum_{\langle v,w\rangle_{\rm pl}}\sigma_v\sigma_w
        +t\sum_{\langle v,w\rangle_z}\sigma_v\sigma_w
        +H\sum_{v\in\Lambda}\sigma_v\right).
\]
Each undirected bond is counted once. The dimensionless pressure \(p(K,t,H)\) is the limit
of \(|\Lambda|^{-1}\log Z_\Lambda\) along rectangular boxes with all sides tending to
infinity. Cutting bonds of total strength \(b\) changes the logarithm by at most \(b\),
giving existence by tiling and agreement of the free and periodic limits. Put
\(p_2(K,0)=p(K,0,0)\), and let \(K_{\rm sq}=\frac12\log(1+\sqrt2)\). Throughout, \(a\) is
the physical \textbf{axial} spacing of the square lattice in the plane. The layer index
remains discrete. For fixed \(x,y\in\mathbb R,\ \lambda\ge0\), put
\[
  \begin{aligned}
    K_a &= K_{\rm sq}+xa,\qquad t_a=\lambda a^{7/4},\qquad H_a=ya^{15/8},\\
    P_a(x,\lambda,y) &= a^{-2}\big[p(K_a,t_a,H_a)-p_2(K_a,0)\big].
  \end{aligned}
  \tag{1}
\]
Only sufficiently small \(a>0\) enter, so \(K_a>0\). The planar pressure at the
\textbf{same temperature} in~(1) removes the whole uncoupled zero-field background,
including its singular temperature dependence.

\medskip
\noindent\textbf{Conditional Theorem~1 (pressure and field).}
Assume the uniform horizontal-boundary estimate in Lemma~5, the area and height limit
exchanges in~(13)--(15), and the source-moment domination in Lemmas~3--4. For joint
continuity also assume the uniform thermal comparison of Section~5. Then \(P_a\) has a
finite full-sequence limit \(\Psi(x,\lambda,y)\). This function is jointly continuous. At
fixed \(x\) it is jointly convex on \([0,\infty)\times\mathbb R\) in \((\lambda,y)\) and
even in \(y\). For \(d>0\),
\[
  \Psi(x,\lambda,y)=d^2\Psi(x/d,\lambda/d^{7/4},y/d^{15/8}).
  \tag{2}
\]
At every \(y\ne0\), the field derivatives of each fixed order converge locally uniformly on
its real half-axis. In particular, for the lattice magnetization \(m=\partial_H p\),
\[
  \lim_{a\downarrow0}a^{-1/8}m(K_a,t_a,ya^{15/8})
        =\partial_y\Psi(x,\lambda,y).
  \tag{3}
\]
The right side of~(3) is the magnetic equation of state in this crossover limit. Its
pressure at \(y=0\) equals the weak-coupling zero-field excess, and \(\Psi(x,0,0)=0\).

For \(x<0\), write \(G_{2,a}(z)=\langle\sigma_0\sigma_z\rangle_{K_a}\),
\(g_x(u)=\lim_{a\downarrow0}a^{-1/4}G_{2,a}([u/a])\) for \(u\ne0\), and
\(C_x=\int_{\mathbb R^2} g_x(u)\,du\). Thus \(0<C_x=|x|^{-7/4}C_{-1}<\infty\). Write
\(\chi_3(K,t)=\sum_{z,j}\langle\sigma_{0,0}\sigma_{z,j}\rangle_{K,t}^{f}\), with the free
zero-field state and field normalization in~(1).

\medskip
\noindent\textbf{Proposition~A (uniform lattice susceptibility near decoupling).}
Fix \(x<0\). Define \(C_a=a^{7/4}\chi_2(K_a)\) and
\(X_a(\lambda)=a^{7/4}\chi_3(K_a,\lambda a^{7/4})\). There exist \(a_x,\lambda_x,d_x>0\)
such that for every \(0<a<a_x\) and \(0\le\lambda<\lambda_x\),
\[
  |X_a(\lambda)-C_a-2\lambda C_a^2|\le d_x\lambda^2,\qquad
  \lim_{\substack{a\downarrow0\\\lambda\downarrow0}}
  \frac{X_a(\lambda)-C_a}{\lambda}=2C_x^2.
  \tag{A}
\]
For every fixed \(0\le2\lambda C_x<1\), the scaled two-point mass of the full stack has
uniformly bounded exponential moments in \((az,j)\), as in~(17a). The proposition holds
independently of Conditional Theorem~1.

\medskip
\noindent\textbf{Proposition~A.1 (quadratic susceptibility response at decoupling).}
Fix \(x<0\), set \(s=a^{7/4}\), and use the zero-field infinite-volume free state at
\(K_a=K_{\rm sq}+xa,\ t=\lambda s\). Let \(S_{4,a}(0,z,u,v)\) be the raw four-spin
expectation in one uncoupled plane. Write \(S_{4,x}\) for its continuum limit with factor
\(a^{-1/2}\) at distinct physical points, in the axial normalization of \(g_x\). Define
\[
  D_x=\int_{(\mathbb R^2)^3}g_x(u-v)
  \big[S_{4,x}(0,z,u,v)-g_x(z)g_x(u-v)\big]\,d^2z\,d^2u\,d^2v .
  \tag{A.1a}
\]
Define \(D_a\) by the analogous lattice sum over all \(z,u,v\in\mathbb Z^2\), with \(s^3\)
multiplying the sum and \(G_{2,a},S_{4,a}\) in place of \(g_x,S_{4,x}\). The integral
converges absolutely, \(D_a\to D_x\), and \(0<D_x<2C_x^3\). The strict upper endpoint is
proved with Theorem~2.4. Put \(L_\lambda=1+\log(1/\lambda)\). For all sufficiently small
\(a,\lambda>0\), with a remainder constant depending only on \(x\),
\[
  X_a(\lambda)=C_a+2\lambda C_a^2+\lambda^2(2C_a^3+D_a)
                   +O_x(\lambda^3L_\lambda^2).
  \tag{A.1b}
\]
For any relative rate at which the two parameters tend to zero,
\[
  \lim_{\substack{a\downarrow0\\ \lambda\downarrow0}}
  \frac{X_a(\lambda)-C_a-2\lambda C_a^2}{\lambda^2}=2C_x^3+D_x .
  \tag{A.1c}
\]
In particular, Theorem~2 gives the right-hand expansion of the physical zero-field
curvature \(\mathcal X(x,\lambda)\) by first taking \(a\downarrow0\) in~(A.1b) at fixed
small \(\lambda>0\). Its quadratic coefficient lies in \((2C_x^3,4C_x^3)\).

\medskip
\noindent\textbf{Theorem~2 (disordered-region pressure and susceptibility).}
Fix \(x<0\) and \(\lambda\ge0\) with \(2\lambda C_x<1\). For every fixed \(y\in\mathbb R\)
the excess pressure in~(1) has a finite full-sequence limit \(\Psi(x,\lambda,y)\). At fixed
\(x\) this function is jointly convex on \([0,(2C_x)^{-1})\times\mathbb R\) and even in
\(y\). Its zero-field curvature satisfies
\[
  C_x\le \mathcal X(x,\lambda)
     :=\lim_{a\downarrow0}X_a(\lambda)=\partial_y^2\Psi(x,\lambda,0)
     \le \frac{C_x}{1-2\lambda C_x}.
  \tag{4}
\]
At each fixed \(x<0\), Proposition~A further gives
\[
  \mathcal X(x,\lambda)=C_x+2\lambda C_x^2+O_x(\lambda^2)
        \qquad(\lambda\downarrow0).
  \tag{5}
\]
Applying~(4) to~(A.1b) refines (5) to
\(\mathcal X(x,\lambda)=C_x+2\lambda C_x^2+\lambda^2(2C_x^3+D_x)+O_x(\lambda^3L_\lambda^2)\).
The theorem uses the finite-patch comparison~(17b) and the published planar inputs. The
inequality \(2\lambda C_x<1\) is sufficient for this construction. It gives no equality
locating the phase boundary.

\medskip
\noindent\textbf{Corollary~2.1 (joint parameter convergence and the zero-field limit).}
On every compact subset of
\[
  \mathcal U=\{(x,\lambda,y):x<0,\ \lambda\ge0,\ 2\lambda C_x<1,\ y\in\mathbb R\}
\]
in its relative topology, \(P_a\to\Psi\) and \(\partial_yP_a\to\partial_y\Psi\) uniformly.
Here \(\partial_yP_a=a^{-1/8}\partial_Hp\). The limit \(\Psi\) is jointly locally Lipschitz
in all three variables in this region. Put \(F_a(y)=P_a(x,\lambda,y)-P_a(x,\lambda,0)\). On
any allowed compact set of \((x,\lambda)\), there are \(D,a_0>0\) such that for every
\(0<a<a_0\) and \(0<|y|\le1/2\),
\[
  0\le X_a(\lambda)-2F_a(y)/y^2\le D|y|^{1/2},\qquad
  0\le X_a(\lambda)-F_a'(y)/y\le D|y|^{1/2}.
  \tag{5a}
\]
Consequently both quotients tend to \(\mathcal X(x,\lambda)\) as \(a\downarrow0\) and
\(y\to0\) jointly at fixed \(x,\lambda\). The convergence of \(X_a\) to \(\mathcal X\) is
uniform on allowed compact sets of \((x,\lambda)\).

\medskip
\noindent\textbf{Corollary~2.2 (differential susceptibility through zero field).}
Let \(E\) be any compact subset of \(\{(x,\lambda):x<0,\ \lambda\ge0,\ 2\lambda C_x<1\}\).
For each \(Y<\infty\), \(Y\ge0\), the scaled differential susceptibility
\(\partial_y^2 P_a=a^{7/4}\partial_H^2 p(K_a,t_a,ya^{15/8})\) converges uniformly on
\(E\times[-Y,Y]\) to the jointly continuous function \(\partial_y^2\Psi\). There are
\(a_E,D_E>0\) such that for every \((x,\lambda)\in E\), \(0<a<a_E\) and \(0<|y|\le1/4\),
\[
  0\le X_a-Q\le D_E |y|^2(1+\log(1/|y|))^3,\qquad
  Q\in\left\{\frac{F_a'(y)}{y},\ \frac{2F_a(y)}{y^2},\ F_a''(y)\right\}.
  \tag{5b}
\]
At \(y=0\), \(F_a''(0)=X_a\).

\medskip
\noindent\textbf{Theorem~2.3 (pressure through the boundary of the susceptibility criterion).}
Let \(\lambda_b(x)=(2C_x)^{-1}\) for \(x<0\) and let
\[
  \mathcal D=\{(x,\lambda,y):x<0,\ 0\le\lambda\le\lambda_b(x),\ y\in\mathbb R\}.
\]
The real pressures \(P_a\) converge locally uniformly on \(\mathcal D\) to a jointly
locally Lipschitz function \(\Psi\) satisfying (2). For each fixed \(x<0\), \(\Psi\) is
even in \(y\) and jointly convex on \([0,\lambda_b(x)]\times\mathbb R\) in \((\lambda,y)\).
For each fixed pair \((x,\lambda)\) in this domain, its field dependence extends
holomorphically to each open half-plane \(\operatorname{Re}y>0\) and
\(\operatorname{Re}y<0\) from the corresponding real half-axis. Every fixed-order field
derivative converges locally uniformly on \(\mathcal D\cap\{y\ne0\}\).

More generally, along any sequence \(a_n\downarrow0\),
\((x_n,\lambda_n,y_n)\to(x,\lambda,y)\in\mathcal D\) with \(\lambda_n\ge0\), the lattice
pressures converge to this limit. Approaches to \(\lambda_b(x)\) may have
\(\lambda_n>\lambda_b(x_n)\). For \(y\ne0\) the same statement holds for the field
derivatives. At \(2\lambda C_x=1,\ y=0\) the value of the pressure follows by continuity
from the strict region. Theorem~2.4 identifies the finite zero-field susceptibility there.

At \(\lambda=0\) the limiting pressure fails to be jointly convex in \((x,y)\). In
particular the three-variable pressure violates the convexity inequality on a compact line
segment in the domain. The proof below gives a strict midpoint violation inside
\(2\lambda C_x<1\).

\medskip
\noindent\textbf{Theorem~2.4 (strict improvement of the susceptibility criterion).}
There is an \(r_\chi>1\), independent of \(x<0\), such that on
\(0\le2\lambda C_x<r_\chi,\ y\in\mathbb R\), the pressure and its first two field
derivatives converge locally uniformly in the three real parameters. Its zero-field
curvature is finite and equals
\(\mathcal X(x,\lambda)=\lim_{a\downarrow0}a^{7/4}\chi_3(K_a,\lambda a^{7/4})\). The direct
and differential field estimates~(5a)--(5b) hold on compact subsets of this enlarged
region. The pressure and the nonzero-field conclusions of Theorem~2.3 extend to
\(2\lambda C_x=r_\chi\).

One choice of \(r_\chi\) uses a point strictly inside the original region. Write
\(C=C_{-1}\) and choose a sufficiently small fixed \(\ell>0\), set
\(X=\mathcal X(-1,\ell)\), and put
\[
  L_*=\ell+(2X)^{-1},\qquad r_\chi=2C L_*>1.
  \tag{25}
\]
At \(x=-1\) and \(\ell\le\lambda<L_*\), the upper bound for the limiting susceptibility is
\(X/[1-2(\lambda-\ell)X]\). For \(0\le K<K_{\rm sq}\) let
\(t_c(K)=\inf\{t\ge0:m_+(K,t)>0\}\) be the vertical coupling threshold at fixed horizontal
coupling \(K\). Then
\[
  \liminf_{K\uparrow K_{\rm sq}}2\chi_2(K)\tanh t_c(K)\ \ge\ r_\chi>1.
  \tag{26}
\]
The separation from 1 in~(25) is implicit. The inequality describes the anisotropic
approach to decoupled critical planes.

Proposition~B in the supplement gives the separate zero-field pressure expansion for
ordered square layers and small scaled interplane coupling.

Harbus, Hankey, Stanley and Chang~\cite{HHSC1973} proposed a homogeneous Gibbs potential
for these Ising planes, including both uniform and staggered fields. Setting the staggered
field to zero and using the area rescaling \(d^2\) converts their respective temperature,
interplane and uniform-field powers \(1/2,7/8,15/16\) into the weights \(1,7/4,15/8\)
in~(2). Citteur and Kasteleyn~\cite{CK1972} studied the critical behaviour of the second
and third susceptibility derivatives in \(\tanh(t)\) at decoupling. Liu and
Stanley~\cite{LS1973} derived identities for the first few anisotropy derivatives at
decoupling. Proposition~A.1 controls the remainder along simultaneous thermal and
interplane limits and expresses the returning contribution as a massive planar integral.
Borel and co-authors~\cite[Theorem~1]{BorelEtAl} proved the sufficient lattice criterion
\(2\chi_2(K)\tanh t<1\) for this stack. Equation~(26) gives a strictly larger asymptotic
lower bound as \(K\uparrow K_{\rm sq}\). The spatial moment estimate in Section~6 supplies
the tightness used in~(4).

Basaiawmoit and Singh~\cite{BS1983} developed approximants for the susceptibility crossover
function of quasi-two-dimensional Ising systems using high-temperature series and Padé
approximation. The finite-patch estimates below address the thermodynamic existence and
local uniformity questions. Enting~\cite{Enting1973} also published upper bounds for
anisotropic models and a subsequent correction~\cite{Enting1973Erratum}.

For a single critical plane Camia, Garban and Newman~\cite{CGN2} constructed a continuum
spin field in a vanishing magnetic field. In a bounded critical double layer with plus
boundary, Junnila, Saksman and Webb~\cite[Theorems~1.5 and~1.6]{JSW} constructed the
product spin field and its perturbation by a compactly supported source. In (1) both
individual spins and neighbouring-layer products receive sources. The interfaces share
intermediate layers, and the temperature, the horizontal observation area and the height
all enter the estimates.

\section{Planar input and a local moment estimate}

Sections~2--5 develop the conditional pressure construction. Lemmas~3--5 record the
proposed estimates and their arguments. The boundary, source and temperature uniformity
requirements are listed in the opening declaration. Section~6 proves Theorems~2, 2.3 and
2.4 and Propositions~A and A.1 on their stated domains.

Use independent full-plane, spin-flip symmetric Ising layers at \(K_a\). For \(x>0\),
choose the plus or minus infinite-volume pure state with equal probability, independently
for each layer. For \(x\le0\), use the unique zero-field state. For separated planar points
the mass-\(m\) square-lattice scaling functions apply with rhombus side \(\delta=a/\sqrt2\)
and \(m=-2x\) on the physical white lattice. Indeed
\(\tan\widehat\theta=2e^{-2K}/(1-e^{-4K})=1/\sinh(2K)\). With the elliptic nome \(q\),
\(\tan\widehat\theta=1+4q+O(q^2)\), so \(q=-x\delta+O_x(\delta^2)\). For \(x\ne0\)
replacing \(\delta\) by \(2q/(-2x)\) rescales coordinates by \(1+O_x(a)\) and realizes the
exact fixed-mass parametrization with the same spin weights. Park's Theorem~1~\cite{Park}
gives the ordered plus branch on faces of \(\Lambda\) at negative mass and the disordered
free branch on faces of \(\Lambda^*\) at the opposite positive mass, for separated marks of
order \(n\ge2\). For \(x<0\) choose \(\Lambda^*\) so that its face centres coincide with
the physical spin grid, up to translating the entire square lattice. On that free branch a
disagreeing bond carries relative weight
\(\tan(\widehat\theta/2)=e^{-2K_a}\)~\cite[definition of the finite measure]{Park}. The
free boundaries on corresponding finite sets and all spin monomials therefore agree
termwise. The equality uses a relabelling of two copies of the same spin model.
Kramers--Wannier duality fixes \(q^*=-q\) between the two temperatures. Repeated lattice
marks reduce via \(\sigma^2=1\). Odd expectations vanish in the symmetric reference states.
CIM's full-plane two-point theorem covers both mass signs, and its bounded-domain
multipoint theorem supplies the wired even moments at negative mass in a smooth domain used
below~\cite[Theorems~1.1 and~1.3, Remark~1.4 and equation~(2.4)]{CIM}.

\medskip
\noindent\textbf{Proposed Lemma~3 (uniform source moments).}
In the square \(D=(0,k)^2\) at fixed integer \(k\), use \(h\) independent reference layers,
each with either full-plane, free, or plus boundary. Sum a horizontal window field over the
layers and a vertical interaction over its \(h-1\) interfaces. For bounded \(x,\lambda,y\),
the exponential moments of the scaled sources and their power series are bounded uniformly
in \(a\) at fixed \(h,k\). The same estimates hold for any bounded multiple of their
absolute values.

\smallskip
\noindent\textit{Proposed argument.}
First bound a single conditional mean in an interior disc of physical radius \(r\le1\). Any
exterior spins give a mean of absolute value at most the plus-boundary mean by
ferromagnetic boundary monotonicity and spin flip. Let \(n=\lfloor r/a\rfloor\),
\(|x|\le X\). Then \(K_a\le K_{\rm sq}+(X+1)/n\) for \(n\ge1\). Shrink the disc to a
smooth-disc approximation of comparable size contained in it. Choose a second site at
distance comparable to \(r\), with both sites in the interior and interchanged by half-turn
symmetry of the smaller disc about their midpoint. The product of their equal plus means is
bounded by their plus two-point function, by Griffiths' inequality. After rescaling by
\(n\), the larger ferromagnetic coupling corresponds to a fixed negative mass, with the
\(1+O(1/n)\) mesh adjustment above. The wired even two-point function in this disc is the
plus two-point function and CIM's smooth-domain theorem bounds it by \(C_X n^{-1/4}\).
Bounded \(n\) is covered by \(|\sigma|\le1\). The conditional mean is thus bounded by
\(C_X(a/r)^{1/8}\).

Each ordered source insertion has one layer label \(j\), or an interface label \((j,j+1)\).
A field insertion contributes one spin and a factor \(a^{15/8}\), an interface contributes
two spins and \(a^{7/4}\). In a Riemann sum with cell area \(a^2\), this leaves one factor
\(a^{-1/8}\) per spin. For insertion locations \(u_i\in D\), set
\(r_i=\min(1,\operatorname{dist}(u_i,\partial D),\min_{\ell\ne i}|u_i-u_\ell|)\), omitting
the last minimum at order one. In each layer condition on the outside of disjoint,
nonadjacent discs of radii at most \(r_i/8\) about the rounded marks with \(r_i>16a\),
reducing radii by a fixed factor if needed. No such disc contains another mark. For the
remaining marks use \(|\sigma|\le1\), including repeated lattice positions. One layer
occurrence contributes at most \(C_X r_i^{-1/8}\). The normalized product across layers is
bounded by \(C_X^{2n}\prod_i r_i^{-1/4}\). The squared-norm bound in CSZ
Lemma~8.3~\cite[equation~(8.16)]{CSZ} gives
\[
  \int_{D^n}\prod_{i=1}^n r_i^{-1/4}\,d^{2n}u
          \le C_k^n(n!)^{1/4}.
  \tag{6}
\]
Capping the distances at 1 changes the constant by a factor depending on the diameter of
\(D\). Including the at most \(2h-1\) label choices at each insertion preserves the
factorial exponent. The exponential series converges at every fixed complex source. For
absolute exponential moments use both signs for each of the field and interface sums and
bound each exponential by the same absolute series.

\section{The finite observation window}

For \(B\subset\mathbb Z^2\) finite and \(h\) layers define the two sources
\[
  V_B=\sum_{z\in B}\sum_{j<h}\sigma_{z,j}\sigma_{z,j+1},
  \qquad S_B=\sum_{z\in B}\sum_{j=1}^h\sigma_{z,j},
  \tag{7}
\]
where interface labels run from 1 to \(h-1\). For a planar boundary law \(b\) put
\(M_b(B;E)=\mathbb E_b^{\otimes h}\exp(t_aV_E+H_aS_E)\), \(E\subset B\). In \(M_\infty\)
the sources act only in \(E\) and the reference plane is infinite. Take integer
\(n=\lfloor1/a\rfloor\), \(B=\{1,\ldots,kn-1\}^2\).

\medskip
\noindent\textbf{Proposed Lemma~4 (window limit).}
For fixed \(k,h,x\) the functions \(M_\infty(B;B)\) converge to a finite positive
\(\mathcal M_{h,k,x}(\lambda,y)\) for real \((\lambda,y)\).

\smallskip
\noindent\textit{Proposed argument for \(x\ne0\).}
For each ordered list of source labels \(\tau_1,\ldots,\tau_q\), let
\(I_j=\{i:\tau_i\text{ contains layer }j\}\). Write \(s_{\tau_i}=y\) for a field insertion
and \(s_{\tau_i}=\lambda\) for an interface. Let \(G_x^{(q)}\) be the limiting \(q\)-spin
correlation of a symmetric planar reference layer with the axial factor \(a^{-q/8}\)
included. Take \(G_x^{(0)}=1\) and all odd terms zero. Independence gives
\[
  \mathcal M_{h,k,x}(\lambda,y)=
  \sum_{q=0}^\infty\frac1{q!}
  \sum_{\tau_1,\ldots,\tau_q}
   \Big(\prod_{i=1}^{q}s_{\tau_i}\Big)
   \int_{D^q}\prod_{j=1}^h
       G_x^{(|I_j|)}\big((u_i)_{i\in I_j}\big)\,d^{2q}u.
  \tag{8}
\]
The factors are per \textbf{layer}. Two consecutive interfaces have a common layer and use
the corresponding multipoint function there. Park's theorem gives convergence away from
collisions. Equation~(6) controls their neighbourhoods and the series. Extending cellwise
spin fields to \(D\) changes either integrated source by a quantity tending to zero
uniformly in the spins, since the symmetric difference of the windows contains \(O_k(1/a)\)
lattice sites.

\smallskip
\noindent\textit{Proposed argument for \(x=0\).}
We give a construction using the critical full-plane field. Write
\(\varphi_{a,j}(u)=a^{-1/8}\sigma_{[u/a],j}\) on axial cells and
\(C_{a,x}(u,v)=\mathbb E\varphi_{a,j}(u)\varphi_{a,j}(v)\). On \(D^2\) these kernels
converge in \(L^2\) to \(g_x(u-v)\) at every fixed \(x\), including zero. In the full plane
the disc argument about the two marks needs only their separation, giving the
integrable-square majorant \(C_X\min(1,|u-v|)^{-1/4}\) for the kernels. The full-plane
two-point asymptotic~\cite[Theorem~1.1]{CIM} also converts the normalization by a
fixed-separation covariance in Section~4 of Camia, Garban and Newman to a constant multiple
of the axial normalization used here. For any finite grid partition of \(D\), block
integrals of the critical fields converge jointly in distribution by the full-plane
magnetization-field theorem~\cite[Theorem~1.2]{CGN1}. To pass from smooth tests to
indicators, approximate the indicators on \(D\) in \(L^2\). The variance of the
test-function error is bounded by the uniformly bounded operator norm of \(C_{a,0}\) times
its squared \(L^2\) error. Replacing a smooth test at the lattice point by its cell average
costs \(O(a^{7/8})\).

Let \(P\) be the \(L^2(D)\) projection onto constants on the grid blocks, \(Q=I-P\), and
\(Y_{a,j}=\int_D\varphi_{a,j}\varphi_{a,j+1}\). The block approximation uses
\(Y_{a,j,P}=\int_D(P\varphi_{a,j})(P\varphi_{a,j+1})\). Independence of the two symmetric
planes and orthogonality give
\[
  \mathbb E|Y_{a,j}-Y_{a,j,P}|^2
        =\|Q C_{a,x}Q\|_{\rm HS}^2.
  \tag{9}
\]
Here \(\|\cdot\|_{\rm HS}\) is the Hilbert--Schmidt norm. First take \(a\downarrow0\) at
fixed \(P\), then refine nested grids so \(P\to I\) strongly. Approximation of the limiting
kernel by finite-rank kernels makes the right side tend to zero. The finite-grid
observables are polynomials in jointly convergent block integrals in \(h\) independent
layers. Consequently all sources in~(7), with their respective powers of \(a\), have a
unique joint limiting law. Lemma~3 gives uniform integrability of the exponentials and
proves the window limit at criticality. Positivity of each limit follows also from Jensen's
inequality, since the reference source observables are centered.

\section{Passing to infinite area and thickness}

We prove a uniform estimate at real parameters
\(|x|\le X,\ 0\le\lambda\le L_0,\ |y|\le Y_0\). Spin flip allows \(y\ge0\) below. Let
\(f,+\) denote the free and exterior-plus planar laws on \(B\). Expand each new field or
bond term using its hyperbolic cosine and tangent. All coefficients are nonnegative. The
first and second Griffiths inequalities~\cite{KS} give
\[
  M_f(B;B)\ \le M_\infty(B;B)\ \le M_+(B;B).
  \tag{10}
\]
For each even monomial the free finite-box expectation increases on adding further
ferromagnetic bonds, and pinning exterior spins plus gives the upper comparison. Odd
monomials in symmetric layers vanish.

\medskip
\noindent\textbf{Proposed Lemma~5 (horizontal boundary).}
For \(k\ge10\) there is \(C=C(X,L_0,Y_0)\), independent of \(k,h,a\) at sufficiently small
\(a\), such that
\[
  0\le \log M_+(B;B)-\log M_f(B;B)\le C h k.
  \tag{11}
\]

\smallskip
\noindent\textit{Proposed argument.}
Put \(Q_0=\{3n+1,\ldots,(k-3)n-1\}^2\). In a single free, untilted planar layer the
probability of a nearest-neighbour plus-spin circuit around \(Q_0\), at positive lattice
distance from it and the exterior, is at least \(\exp(-C_X k)\). In FK variables
\(p_b=1-e^{-2K_a}\) gives \(n|p_b-p_{b,c}|\le C_X\). The near-critical rectangle
theorem~\cite[Theorem~1.3]{DGP} gives a positive open-crossing probability for aspect
ratios 1 and 2 under every boundary wiring. Along each of the four sides of the core take a
strip of width \(n\) between distances \(n\) and \(2n\) from the exterior. Require long
crossings in \(2n\times n\) rectangles shifted by \(n\), and transverse crossings in their
overlaps. Join adjacent strips in their common corner squares. Positive association gives
probability at least \(c_X^{Ck}\) for these \(O(k)\) conditions. The four strip crossings
give a closed open walk of nonzero winding about the core, hence a surrounding simple
circuit. Its FK cluster, chosen from the edges alone, has probability \(1/2\) to receive
the plus sign in the free Edwards--Sokal coupling~\cite{ES}.

Reveal the boundary spins of \(B\), then repeatedly reveal all unseen neighbours of
revealed \emph{negative} spins until the queue empties. A complete exploration history
imposes conditions only on revealed spins. Every exterior neighbour of the remaining unseen
set \(U\) is positive. A surrounding plus circuit ensures \(Q_0\subset U\). For each
successful history the conditional law in \(U\) is its plus law by the spatial Markov
property. Equivalently this law is obtained from the \(B,+\) law by pinning
\(B\setminus U\) plus, since this imposes exactly the same neighbours on \(U\). The
conditional expectation of each spin monomial in \(Q_0\) is nonnegative and at least its
expectation in \(B,+\). Take the \(h\) independent histories and expand the sources with
nonnegative coefficients. The exponential on the complement of success is positive. Thus
\[
  M_f(B;B)\ge M_f(B;Q_0)\ge e^{-C_Xhk}M_+(B;Q_0).
  \tag{12}
\]
The first inequality increases nonnegative bonds and fields in the annulus.

Keep the sources in \(Q_0\) and interpolate both annular sources from zero to their full
values along a straight line. The derivative of the log partition function is a nonnegative
linear combination of one-spin and vertical-pair expectations. It increases on pinning plus
all annular rows and columns with index a multiple of \(n\). Integrate this comparison
before removing the pinning parameter. In the pinned difference the core and its boundary
weights cancel. The annulus has \(k^2-(k-6)^2\) cells of side \(n-1\) with exterior-plus
law, and \(O(kn)\) pinned sites per layer. The latter contribute at most
\(Chk(t_a+H_a)/a\). In each cell split the interaction exponential into odd interfaces,
even interfaces and the single-layer fields. Hölder's inequality with exponents 3 and layer
independence bound its logarithm by
\[
  \frac{h-1}{3}\log\mathbb E_{+}^{\otimes2} e^{3t_a V_{\rm cell}^{(2)}}
  +\frac h3\log\mathbb E_+e^{3H_a S_{\rm cell}^{(1)}} .
\]
Lemma~3 gives \(O(h)\) per cell uniformly in \(a\). The pinned-site term is \(O(hk)\) since
\((t_a+H_a)/a=O(a^{3/4})\). Together with~(12) this proves~(11). All comparisons concern
source-dependent log ratios. In particular, they retain their uniformity after the pressure
rescaling.

Write \(D(t,H)=p(K_a,t,H)-p_2(K_a,0)\) and let \(D_h(t,H)\) be the corresponding pressure
increment per spin in a stack of \(h\) layers with open top and bottom and infinite
horizontal area. Put \(N=kn-1\). Tiling the horizontal plane by free \(N\times N\) squares
gives a lower bound by turning on the sources after cutting their horizontal boundary
bonds. For the upper bound interpolate the same sources after pinning rows and columns at
spacing \(N+1\). There are \(2N+1\) pinned sites per planar period. The source derivatives
on these sites are bounded by \(hH_a+(h-1)t_a\) per site in the interpolation with unit
parameter range. It follows that
\[
  \frac{\log M_f(B;B)}{hN^2}\le D_h(t_a,H_a)\le
  \frac{\log M_+(B;B)+(2N+1)[(h-1)t_a+hH_a]}{h(N+1)^2}.
  \tag{13}
\]
Both bounds follow first on horizontal tori tiled exactly by the corresponding periods and
then in the area limit. The grid term in~(13) divided by \(a^2\) is
\(O((a^{3/4}+a^{7/8})/k)\).

For the height comparison fix \(h\ge2\) and a periodic height divisible by \(h\). Omit
every \(h\)-th interface at each of its \(h\) offsets. In the reference measure of
independent planar layers, the geometric mean of the resulting exponentials at coupling
\(t\) is the exponential at \((1-1/h)t\). All \(h\) exponentials contain the complete
uniform field. Taking expectations and applying Hölder, then adding the omitted
ferromagnetic interfaces for the opposite inequality, gives
\[
  D((1-1/h)t,H)\le D_h(t,H)\le D(t,H).
\]
Convexity in \(t\), with successive intervals of lengths \(t/h\) and \(t\), gives
\[
  0\le D(t,H)-D_h(t,H)\le [D(2t,H)-D(t,H)]/h.
  \tag{14}
\]
The height-two upper comparison gives \(D(2t_a,H_a)\le D_2(4t_a,H_a)\). Apply just the
pinned unit-cell upper bound in~(13) at \(k=1,h=2\), and use Lemma~3. This yields
\(D(2t_a,H_a)\le C a^2\) with \(C\) independent of \(a\). The horizontal size and height of
the physical lattice have already tended to infinity at fixed \(a\).

For each fixed \(h,k\) the upper and lower limits of~(1) lie within \(C(k^{-1}+h^{-1})\) of
\[
  b_{h,k,x}(\lambda,y)=\frac{\log\mathcal M_{h,k,x}(\lambda,y)}{hk^2}.
  \tag{15}
\]
Indeed \(aN\to k\) and equations~(10)--(14) control all replacements. The difference of the
upper and lower limits is at most \(2C(k^{-1}+h^{-1})\), which can be made arbitrarily
small. This proves full-sequence existence in~(1) and gives the error bound
\(|\Psi-b_{h,k,x}|\le C(k^{-1}+h^{-1})\).

\section{Continuity, convexity and nonzero field}

Spin flip in every layer gives evenness in \(y\). For fixed \(x\) the logarithm of the
finite-volume partition function is jointly convex in the two linear parameters
\(\lambda,y\), by Hölder. The subtracted term is independent of them, and pointwise limits
preserve this inequality. The temperature-dependent background in~(1) changes with \(x\).
Equation~(2) follows by substituting \(a'=da\) in exactly the same lattice pressure.

The planar two-point scaling kernel \(g_x\) depends continuously on \(x\) in \(L^2(D^2)\).
The full-plane massive kernels are smooth at positive separation. Spatial scaling expresses
each sign branch as \(|x|^{1/4}g_{\operatorname{sgn}x}(|x|u)\). The common short-distance
critical asymptotic in CIM Theorem~1.1~\cite{CIM} identifies their limits as \(x\to0\). The
bound used before~(9) gives dominated convergence. Here the Hilbert--Schmidt kernel on
\(D^2\) is \((u,v)\mapsto g_x(u-v)\).

At a given mesh couple two planar FK configurations at thermal parameters \(x,x'\) by
monotone coupling with wired boundary at infinity. Work first in a larger wired box and
pass to a coupled infinite-volume subsequence. Assign independent fair signs to all
clusters, including any wired cluster. This recovers the symmetric reference states. In
each coarser cluster let \(w_i\) be the areas of fine clusters in \(D\) multiplied by
\(a^{-1/8}\), \(W=\sum_i w_i\), and choose a maximizing \(j\) by a deterministic rule. Give
the coarse cluster the sign of that fine cluster. Conditioned on both edge configurations,
the signs on either side separately are independent and fair. For \(|f|\le1\), the two
versions of \(\int_D f\varphi_a\) have conditional squared difference, averaged over signs,
bounded for this cluster by
\[
  (W-w_j)^2+\sum_{i\ne j}w_i^2
      \le W^2-\sum_i w_i^2.
\]
The inequality uses \(\sum_{i\ne j}w_i^2\le w_j(W-w_j)\). Summing and averaging gives the
integrated difference of the two connection kernels, \(\int_{D^2}|C_{a,x}-C_{a,x'}|\). This
tends to \(\int_{D^2}|g_x-g_{x'}|\) as \(a\downarrow0\), then to zero as \(x'\to x\). Use
this coupling independently in the finitely many layers. At fixed \(P\), block
magnetizations agree in this limit in mean square and their products in mean absolute
value. For the overlaps first use~(9) with fixed \(P\), send \(a\downarrow0,\ x'\to x\),
and then refine \(P\). Lemma~3 permits truncation of the exponentials uniformly on compact
parameter sets. This proves the joint continuity of \(\mathcal M_{h,k,x}(\lambda,y)\),
including at \(\lambda=0\). The uniform bound in~(15) passes it to \(\Psi\).

For \(y\ne0\), use the Lee--Yang circle theorem~\cite{LY}. On \(\operatorname{Re}y>0\)
choose the branch of each normalized finite-volume log partition function real on the
positive real axis. Its real part is bounded above by the corresponding normalized real
pressure at \(\operatorname{Re}y\). First take the thermodynamic limit at fixed \(a\). On
discs centered on the positive real axis with radius smaller than the centre, the
Borel--Carathéodory inequality bounds the absolute value on smaller discs by the real-part
upper bound and the centre value. Such smaller discs cover the half-plane. Normal families
and equality on the positive real axis give the holomorphic thermodynamic limit. Apply the
same argument to \(P_a\) using its real-axis convergence and monotonicity in nonnegative
real field to bound the real parts on each compact set. The centre values are nonnegative
on the positive axis. Cauchy's formula yields convergence of every fixed field derivative.
Spin flip covers the negative real half-axis. Since \(\partial_y P_a=a^{-1/8}m\), (3)
follows.

\section{The disordered-region pressure and its zero-field curvature}

For \(x<0\), define \(\chi_{2,a}=\sum_z G_{2,a}(z)\). The planar susceptibilities satisfy
\(a^{7/4}\chi_{2,a}\to C_x\), and the measures with masses \(a^{7/4}G_{2,a}(z)\) at \(az\)
are tight as \(a\downarrow0\). To see this, identify \(G_{2,a}\) with the FK connection
probability. Equation (8.6) of Duminil-Copin and Manolescu~\cite[Theorem~1.13]{DM} bounds
it above by \(C\pi_1(R)^2e^{-c|z|/L(p_b)}\), with \(R=\min(|z|,L(p_b))\) for \(|z|\ge1\).
At \(q=2\) their characteristic length has order \(a^{-1}\) at fixed \(x<0\), and the
critical one-arm bound is \(C R^{-1/8}\)~\cite[Lemma~5.4]{DHN}. Thus the cellwise
\(a^{-1/4}G_{2,a}\) is bounded by an integrable multiple of \(|u|^{-1/4}\) near zero and by
\(C_x'e^{-c_x|u|}\) for \(|u|\ge1\). The diagonal cell has mass \(O(a^{7/4})\). Dominated
convergence gives the stated total mass and tails. The change \(a'=|x|a\) gives
\(C_x=|x|^{-7/4}C_{-1}\).

Here is an endpoint-preserving comparison for the coupled system. In a free finite box
\(V\), let \(G(t)_{uv}=\langle\sigma_u\sigma_v\rangle_{t,0}\), keeping \(K_a\) fixed. Let
\(A\) be the symmetric adjacency matrix of the vertical bonds, with one entry in each
direction per bond. At zero field the Lebowitz four-spin inequality~\cite{Lebowitz1974} and
Griffiths' inequality give the \textbf{entrywise} differential bounds
\[
  0\le G'(t)\le G(t) A G(t).
  \tag{16}
\]
Each term in the derivative is a covariance
\(\operatorname{Cov}(\sigma_u\sigma_v,\sigma_i\sigma_j)\). Its two crossed pairings give
the two directed entries of \(A\). With repeated indices the same estimate follows from
\(\sigma_i^2=1\) and nonnegativity.

Where the series converges define \(R(t)=\sum_{n\ge0}t^nG(0)[A G(0)]^n\). It has
nonnegative entries and \(R'=RAR\). For \(E=R-G\),
\[
  E'=R A E+E A G+(G A G-G'),\qquad E(0)=0.
\]
The integral equation has nonnegative coefficients and source, so positive successive
iterations give \(G\le R\). Bound the finite-plane copies of \(G(0)\) by the infinite-plane
\(G_{2,a}\), extend all positive spatial sums, then increase \(V\) to the whole lattice.
For \(2t\chi_{2,a}<1\) this gives the pointwise bound
\[
  G_{3,a}(z,j)\le
      \sum_{n=0}^\infty t^n N_n(j)\,G_{2,a}^{*(n+1)}(z),
  \tag{17}
\]
where \(N_n(j)\) counts \(n\) signed unit vertical steps from 0 to \(j\). The \(\ell^1\)
row norm also ensures convergence for every finite box under the same hypothesis. Borel et
al.'s lattice comparison~\cite[Theorem~1]{BorelEtAl} allows \(\tanh t\) in the sufficient
susceptibility test. Equation~(17) with \(t\) already gives the required strict limiting
region.

For \(0\le2\lambda C_x<1\), put
\(U_a(\theta)=a^{7/4}\sum_z e^{\theta|az|_\infty}G_{2,a}(z)\). The planar exponential
envelope gives \(U_a(\theta)\to\int e^{\theta|u|_\infty}g_x(u)\,du=:U_x(\theta)\) for small
\(\theta\ge0\), with \(U_x(0)=C_x\). Choose \(\theta,\gamma>0\) with
\(2\lambda e^\gamma U_x(\theta)<1\). In (17) use the triangle inequality on the planar
convolution and \(|j|\le n\), \(\sum_j N_n(j)=2^n\). This gives, for all sufficiently small
\(a\),
\[
  a^{7/4}\sum_{z,j}e^{\theta|az|_\infty+\gamma|j|}G_{3,a}(z,j)
  \le \frac{U_a(\theta)}{1-2\lambda e^\gamma U_a(\theta)}.
  \tag{17a}
\]
The right side is bounded independently of \(a\). Taking unit weights gives the upper bound
in~(4) for the upper limit. Removing vertical bonds gives the lower bound in~(4) for the
lower limit.

\subsection*{Finite patches for the pressure}
\addcontentsline{toc}{subsection}{Finite patches for the pressure}

Set \(W=\{1,\dots,\lfloor L/a\rfloor\}^2\), \(B=W\times\{1,\dots,h\}\), \(L,h\ge1\), and
let \(e\) be the upward step. Let \(V_B^\to=\sum_{u\in B}\sigma_u\sigma_{u+e}\) include the
bonds leaving the top of \(B\). Let \(V_B^\circ\) retain only bonds with both endpoints in
\(B\). In the product \(\mathbb E_0\) of disordered infinite planes define
\[
  \begin{aligned}
    S_B &= \sum_{u\in B}\sigma_u,\qquad
      b_{0,a}=\frac{\log\mathbb E_0 e^{t V_B^\to}}{a^2|B|},\\
    b_{H,a} &= \frac1{a^2|B|}\log
      \frac{\mathbb E_0e^{t V_B^\circ+H S_B}}{\mathbb E_0e^{t V_B^\circ}},
      \qquad t=t_a,\quad H=|y|a^{15/8}.
  \end{aligned}
\]
There is \(D_{x,\lambda}<\infty\), independent of \(L,h,y\) and all sufficiently small
\(a\), such that
\[
  0\le P_a(x,\lambda,y)-b_{0,a}-b_{H,a}
        \le D_{x,\lambda}(\lambda^2+y^2)(L^{-1}+h^{-1}).
  \tag{17b}
\]

To prove the field comparison, put \(G=G_{3,a}\), \(\chi=\sum G\), and
\(Q_B=|B|^{-1}\sum_{i,j\in B}G(i-j)\). Tiling by copies of \(B\), the local field log
moment per site exceeds the single-block log moment per site by at most
\(H^2(\chi-Q_B)/2\). Indeed, switch the block fields on successively and integrate the
cross derivatives. FKG and GHS~\cite[Theorem~1.5]{CGN_GHS} bound each mixed site derivative
by zero and \(G(i-j)\), and each pair in different blocks occurs once. The large-box log
moment per site tends to the uniform-field pressure increment by the finite-range surface
bound. The single-block moment here still uses the full coupled zero-field state. To
compare it to \(b_{H,a}\), interpolate all vertical bonds having an endpoint outside \(B\),
leaving the horizontal bonds intact. For each such bond \(uv\), GKS and GHS give
\[
  0\le\langle\sigma_u\sigma_v\rangle_H-\langle\sigma_u\sigma_v\rangle_0
  \le m_u(H)m_v(H),\qquad m_u(H)\le H\sum_{i\in B}G(u-i).
\]
Here the field is supported in \(B\), and the covariance at nonnegative field is at most
its zero-field value. Assign each removed bond to one exterior endpoint \(u\) and bound the
other magnetization by \(H\chi\). Each exterior site is assigned at most two bonds. The
per-site error from this interpolation is at most \(2tH^2\chi(\chi-Q_B)\). The block
overlap fractions and~(17a) give \(a^{7/4}(\chi-Q_B)\le C_{x,\lambda}(L^{-1}+h^{-1})\).
Both bounds were obtained by finite free-box comparison before taking the thermodynamic
limit.

For the zero-field term assign each upward bond to the block containing its lower endpoint.
Cross derivatives between two such bonds are bounded below by zero and, by the Lebowitz
inequality, above by \(K(r)=G(r)^2+G(r+e)G(r-e)\) for their displacement \(r=(z,j)\). The
per-site error from retaining single-block log moments is at most
\(t^2\sum_r K(r)(1-|B\cap(B-r)|/|B|)/2\). The lost fraction is bounded by
\(2|z|_\infty/\lfloor L/a\rfloor+|j|/h\). For sufficiently small \(\theta,\gamma>0\), (17)
and Young's convolution inequality give
\[
  a^{3/2}\sum_r e^{2\theta|az|_\infty+2\gamma|j|}G(r)^2\le C_{x,\lambda}.
\]
Indeed, with \(g_a(z)=e^{\theta|az|_\infty}G_{2,a}(z)\), the weighted \(\ell^2\) norm of
the \(n\)-th convolution term is at most \((2te^\gamma\|g_a\|_1)^n\|g_a\|_2\). The ratio
has a mesh-uniform margin below 1 by~(17a), and \(a^{3/2}\|g_a\|_2^2\) is bounded by the
planar tail estimate. Applying \(2uv\le u^2+v^2\) to the shifted product and multiplying by
\(t^2/a^2=\lambda^2a^{3/2}\) proves the zero-field part of~(17b).

It remains to take the limit of each patch at fixed \(L,h\). The integrals of the
single-plane spin field over any finite set of grid blocks converge jointly in law. For
each joint moment use Park's theorem~\cite[Theorem~1]{Park} for separated marks on the
positive-mass free spin lattice. The Wick pairing upper bound, proved below including
repeated lattice marks, is integrable on the window since each point in a pairing occurs
once and the two-point factors have at worst the singularity \(|u-v|^{-1/4}\). The
resulting moments determine the joint law by the Gaussian moment bounds for each linear
combination of block integrals. Apply this independently in the finitely many layers.
Project the spin fields onto successively finer grid blocks. Equation~(9) and convergence
of the planar two-point kernels in Hilbert--Schmidt norm imply that their
neighbouring-layer overlaps are approximated in mean square. Thus the linear and overlap
sources converge jointly in law.

For uniform integrability choose \(p>1\) so that \(2p\lambda C_x<1\). In each scalar power
of \(p(tV+HS)\), expand the finite sum and bound the moment in each independent plane by
the Wick moment of a Gaussian plane with the same covariance \(\Gamma_W\). With \(A\) the
open layer-path adjacency matrix, the Gaussian quadratic-form matrix is
\(T=pt A\otimes\Gamma_W\). It satisfies \(\|T\|\le2p\lambda C_a<\rho<1\) uniformly for
small \(a\), \({\rm tr}\,T=0\), and
\({\rm tr}\,T^2\le2h(pt)^2|W|\sum_z G_{2,a}(z)^2=O(1)\). The squared norm of its linear
coefficient vector is at most \((pH)^2(h+1)|W|\chi_{2,a}=O(1)\). Each constant here may
depend on the fixed window and parameters. The Gaussian log moment is
\(-\frac12\log\det(I-T)+\frac12 b^\top(I-T)^{-1}b\) and is uniformly bounded. Either sign
of the whole scalar Gaussian exponent has a finite moment, which permits summing its
integrated scalar power series. Consequently both patch log moments converge. Now take
\(L,h\to\infty\) in~(17b) to obtain the full pressure limit. Convexity and evenness follow
at once from~(1).

\subsection*{Identification of the field curvature}
\addcontentsline{toc}{subsection}{Identification of the field curvature}

To identify the common limit let \(B'=[1,N']^2\times[1,h]\) with integer sites and
\(N'=\lfloor L/a\rfloor\). In the infinite zero-field free state put
\(S=\sum_{v\in B'}\sigma_v\), \(Q_{B'}=\langle S^2\rangle/|B'|\). Translation invariance
gives
\[
  Q_{B'}=\sum_{z,j}G_{3,a}(z,j)
  (1-|z_1|/N')_+(1-|z_2|/N')_+(1-|j|/h)_+.
\]
One minus the product of the three overlap fractions is at most \(2|z|_\infty/N'+|j|/h\).
Equation~(17a) thus gives \(0\le a^{7/4}(\chi_3-Q_{B'})\le D_{x,\lambda}(L^{-1}+h^{-1})\)
when \(L,h\ge1\) and \(N'\ge L/(2a)\). Fix \(L,h\) so that this error is at most
\(\epsilon\). Write \(\Delta_Hp=p(K_a,t_a,H)-p(K_a,t_a,0)\). In the zero-field state, tile
by translates of \(B'\). Expand the field factors with nonnegative coefficients for
\(H\ge0\) and use Griffiths' inequality to obtain supermultiplicativity of the block
moments. The log expectation of the field supported on a large box divided by its volume
tends to \(\Delta_Hp\) at fixed \(a\), by cutting boundary bonds in numerator and
denominator. Within one block retain \(1+H^2\langle S^2\rangle/2\), using symmetry and
positivity of the remaining even terms. In a finite free box the GHS inequality~\cite{GHS}
bounds the real positive-field susceptibility by its zero-field value, whose volume average
is bounded by \(\chi_3\). Integrating the upper bound twice, using spin flip, and taking
the box limit gives
\[
  |B'|^{-1}\log\big(1+H^2|B'|Q_{B'}/2\big)
        \le\Delta_Hp\le H^2\chi_3/2.
  \tag{18}
\]
At each mesh covered by~(17), the upper bound and convexity give zero right derivative at
zero field.

Let \(U,V_0\) be the upper and lower limits of \(a^{7/4}\chi_3\), and put
\(D_y=Q(y)=\Psi(x,\lambda,y)-\Psi(x,\lambda,0)\), the limit of the real-field pressure
increments established above. Apply the lower inequality in~(18) along a subsequence
attaining \(U\) and the upper one along a subsequence attaining \(V_0\). At fixed \(L,h\),
\[
  (hL^2)^{-1}\log\big(1+y^2hL^2(U-\epsilon)_+/2\big)
           \le D_y\le y^2 V_0/2 .
\]
Let \(y\to0\) while \(L,h\) are held fixed, then \(\epsilon\downarrow0\). This gives
\(U=V_0\) and \(2D_y/y^2\to U\). At every finite volume the scaled field derivative is
Lipschitz with constant \(X_a\) by GHS and spin flip. This bound is uniform in small \(a\)
by~(17). Passing the resulting bounds on second differences to the thermodynamic and mesh
limits gives \(Q\) a locally Lipschitz first derivative. To see that the ordinary second
derivative at zero exists, convexity first gives \(D'_0=0\). For \(y>0\), bound \(D'_y\) by
the slopes of the chords from \((1-\delta)y\) to \(y\) and from \(y\) to \((1+\delta)y\).
Dividing by \(y\) and then taking \(y\downarrow0,\ \delta\downarrow0\) gives
\(D'_y/y\to U\). Use evenness on the other side. This proves~(4).

\medskip
\noindent\textbf{Proof of Proposition~A.}
The planar two-point envelope at the beginning of this section implies, uniformly for
\(0<a<a_x\) and \(R\ge1\),
\[
  a^{7/4}\sum_{|az|_\infty>R}G_{2,a}(z)\le C e^{-cR},\qquad
  a^{3/2}\sum_z G_{2,a}(z)^2\le C,
\]
with \(C,c>0\) depending on \(x\). Put \(W=\{z:|az|_\infty\le R\}\),
\(C_{a,R}=a^{7/4}\sum_{w\in W}G_{2,a}(w)\), and \(V_W=\sum_{w\in W}\sigma_w\tau_w\) for two
independent full-plane layers. By GKS, the contribution to \(\chi_3\) from one neighbouring
plane dominates the contribution obtained by retaining only the vertical bonds joining
these two planes over \(W\). In that two-plane problem expand the ordinary exponential in
the numerator of each correlation. The coefficients are nonnegative. Summing its one-bond
terms over all endpoints in the neighbouring plane gives
\(t_a\chi_{2,a}\sum_{w\in W}G_{2,a}(w)\). Make a separate comparison with the other
neighbour. The source plane contributes at least \(\chi_{2,a}\), hence
\[
  C_a+\frac{2\lambda C_a C_{a,R}}{\mathbb E e^{\lambda a^{7/4}V_W}}
        \le X_a(\lambda)\le\frac{C_a}{1-2\lambda C_a}.
  \tag{19}
\]
The finite number of tilted bonds allows the two independent reference planes in~(19) to be
obtained by taking free-box limits at fixed \(a,R\).

Set \(b_{a,R}=a^{7/2}\sum_{u,v\in W}G_{2,a}(u-v)^2\le C'R^2\). In one zero-field plane the
random-current switching lemma~\cite[Lemma~2.5]{DT} bounds every \(2k\)-spin moment by the
sum over pairings of products of its two-point functions. Indeed, with source set \(A\) and
a second sourceless current, the component of a distinguished source contains another
source. Sum the possible connection indicators and switch their endpoint pair, then induct
on \(|A|\). Identical marks can first be paired using \(\sigma_u^2=G_{2,a}(0)=1\). In the
two-copy expansion the planar moment is squared. Cauchy--Schwarz bounds the squared pairing
sum by \((2k-1)!!\) times the sum of its squared terms. Summing each squared pairing over
all marks gives \(k\) independent factors of \(\sum_{u,v\in W}G_{2,a}(u-v)^2\). Odd overlap
moments vanish by flipping one plane. Therefore for \(\lambda^2 b_{a,R}<1\),
\[
  1\le\mathbb E e^{\lambda a^{7/4}V_W}
  \le\sum_{k\ge0}\frac{((2k-1)!!)^2}{(2k)!}(\lambda^2 b_{a,R})^k
  =(1-\lambda^2b_{a,R})^{-1/2}.
  \tag{20}
\]

Choose \(R=\max(1,2c^{-1}\log(1/\lambda))\) for small positive \(\lambda\). Then
\(C_a-C_{a,R}=O_x(\lambda^2)\) and the inverse denominator in~(19) is at least
\(1-O_x(\lambda^2[1+\log(1/\lambda)]^2)\). The lower bound in~(19) differs from
\(C_a+2\lambda C_a^2\) by at most \(O_x(\lambda^3[1+\log(1/\lambda)]^2)\) in the downward
direction. The upper bound exceeds it by \(4\lambda^2 C_a^3/(1-2\lambda C_a)\). Since
\(C_a\to C_x\), these two estimates imply (A) uniformly. The fixed-\(\lambda\) convergence
in~(4) now gives~(5).

\subsection*{Proof of Proposition~A.1}
\addcontentsline{toc}{subsection}{Proof of Proposition~A.1}

Write \(G=G_{2,a}\) for the uncoupled planar two-point function and
\(G_j(z)=\langle\sigma_{0,0}\sigma_{z,j}\rangle\) for that of the full stack. Set
\(U_j=s\sum_zG_j(z)\), so \(X_a=\sum_j U_j\). The planar tail used in~(17a) gives positive
\(\theta,B\), depending on fixed \(x<0\), for which
\(s\sum_z e^{\theta|az|_\infty}G(z)\le B\) at all sufficiently small meshes. Take
\(\lambda\) small enough that \(q=2\lambda B\le1/2\). The planar convolution bound~(17),
with the exponential weight distributed along the successive displacements, gives
\[
  U_j^\theta:=s\sum_z e^{\theta|az|_\infty}G_j(z)
        \le Bq^{|j|}/(1-q).
  \tag{A.1d}
\]
Indeed a vertical walk ending at \(j\) takes at least \(|j|\) steps, and there are at most
\(2^n\) walks of length \(n\). This bounds the sum over \(|j|\ge3\) by \(O_x(\lambda^3)\).

For \(k=1,2\), exactly one walk reaches \(+k\) in \(k\) steps. Every other walk takes at
least \(k+2\) steps. Summing (17) without spatial weights therefore gives
\(U_k\le\lambda^k C_a^{k+1}+O_x(\lambda^{k+2})\). For the lower bound retain only the
vertical bonds in \(W_R=\{w:|aw|_\infty\le R\}\) at the \(k\) interfaces between layers
\(0\) and \(k\). Removing the remaining bonds decreases correlations by Griffiths'
inequalities. In independent infinite planes let
\(V_i=\sum_{w\in W_R}\sigma_{w,i}\sigma_{w,i+1}\) and
\(Z_k=\mathbb E_0\exp(\lambda s\sum_{i=0}^{k-1}V_i)\). In the numerator, take one bond from
each interface. The \(k!\) orders cancel the Taylor factorial, and all other terms have
nonnegative expectation. Restrict each of the first \(k\) planar displacements to
\(W_{R/k}\) so every chosen bond lies in \(W_R\). Summing the unrestricted final
displacement gives
\[
  U_k\ge \lambda^k C_a C_{a,R/k}^k/Z_k,\qquad
  C_{a,r}=s\sum_{w\in W_r}G(w).
\]
Hölder's inequality over the interfaces and~(20) give
\(Z_k\le(1-k^2\lambda^2b_{a,R})^{-1/2}\) when \(k^2\lambda^2b_{a,R}<1\), with
\(b_{a,R}\le c_xR^2\) for \(R\ge1\). This comparison allows a layer shared by consecutive
interfaces. Choose \(R=c'_xL_\lambda\) with \(c'_x\) large enough that
\(C_a-C_{a,R/k}=O_x(\lambda^2)\) for both \(k\). Combining the two bounds and using
vertical reflection gives \(U_{\pm k}=\lambda^k C_a^{k+1}+O_x(\lambda^{k+2}L_\lambda^2)\).

To evaluate \(U_0\), retain only the bonds over \(W_R\) between layers \(-1,0\) and
\(0,1\). Denote the resulting source-plane sum by \(U_0^R\). In a finite free box
interpolate the deleted bonds from zero to \(\lambda s\). The covariance for each bond is
nonnegative by Griffiths' inequalities. The Lebowitz inequality in~(16) bounds it above by
two crossed products of correlations, each bounded by the corresponding correlation of the
fully coupled infinite free state. For deleted bonds from \(j\) to \(j+1\) with horizontal
positions in \(S\), summing the source-plane endpoint gives an upper bound
\[
  \lambda\big[U_j(S)U_{j+1}+U_{j+1}(S)U_j\big],\qquad
  U_j(S)=s\sum_{w\in S}G_j(w).
\]
Here the \(s\) in the observable and the \(\lambda s\) from the interpolation compensate
the two factors \(s^{-1}\) in the planar sums. Translation invariance applies to the
infinite-volume bounding correlations. One can first restrict the endpoint to a finite set,
then increase the free boxes, then sum all endpoints by monotone convergence. For
\(j=-1,0\), use \(S=W_R^c\) and \(U_j(S)\le e^{-\theta R}U_j^\theta\). At all other heights
use the whole plane. The contribution there is bounded by a constant times
\(\lambda\sum_{j\ne-1,0}q^{|j|+|j+1|}=O_x(\lambda^4)\). Thus, uniformly in \(a,R\),
\[
  0\le U_0-U_0^R\le c_x\big(\lambda^2e^{-\theta R}+\lambda^4\big).
  \tag{A.1e}
\]

Write \(V=V_{-1}+V_0\), \(Z_R=\mathbb E_0 e^{\lambda sV}\) and
\(N_R=s\sum_z\mathbb E_0[\sigma_{0,0}\sigma_{z,0}e^{\lambda sV}]\) in the three independent
planes. The tilt has finitely many bonds at fixed \(a,R\), so \(U_0^R=N_R/Z_R\). Flipping
both outer layers makes the two series even. Every coefficient is nonnegative by Griffiths'
inequalities, and the endpoint sum follows by monotone convergence of the coefficients. Set
\(\lambda_R=c/(1+R)\), taking \(c=c(x)>0\) small enough that \(2\lambda_R B\le1/2\) and
\(4\lambda_R^2 b_{a,R}\le1/2\). Cauchy--Schwarz on the two interfaces and~(20) give
\(Z_R(\lambda_R)\le\sqrt2\). By (A.1d),
\(N_R(\lambda_R)\le Z_R(\lambda_R)U_0(\lambda_R)\le c_x\). For
\(0\le\lambda\le\lambda_R/2\), the sum of all terms of degree at least four in either
series is therefore \(O_x((\lambda/\lambda_R)^4)\). Both quadratic coefficients are
\(O_x(\lambda_R^{-2})\). Dividing by \(Z_R\ge1\) gives
\[
  \begin{aligned}
    U_0^R &= C_a+\lambda^2D_{a,R}+O_x(\lambda^4(1+R)^4),\\
    D_{a,R} &= s^3\!\!\sum_{u,v\in W_R,\ z\in\mathbb Z^2}\!\!
       G(u-v)\big[S_{4,a}(0,z,u,v)-G(z)G(u-v)\big].
  \end{aligned}
  \tag{A.1f}
\]
A choice of one bond from each interface has odd parity in both outer planes. Two bonds
from one interface give two choices of the outer plane, canceling \(1/2!\). The product
subtracted in~(A.1f) comes from the normalization \(Z_R\).

Griffiths' and Lebowitz' inequalities bound the summand in~(A.1f) between zero and
\[
  G(u-v)G(u)G(z-v)+G(u-v)G(v)G(z-u).
\]
In each product the three displacements form a tree on the four marks. Summing in these
three independent coordinates gives \(C_a^3\) per product after multiplication by \(s^3\).
If either \(u\) or \(v\) lies outside \(W_R\), a displacement on the path from the origin
to that point has physical length at least \(R/2\). The planar exponential moment then
gives \(0\le D_a-D_{a,R}\le c_xe^{-\theta R/2}\). Increase \(c'_x\) in \(R=c'_x L_\lambda\)
so that this last exponential is \(O_x(\lambda^2)\). For all small \(\lambda\),
\(\lambda\le\lambda_R/2\). Equations~(A.1e) and~(A.1f) give
\(U_0=C_a+\lambda^2D_a+O_x(\lambda^4L_\lambda^4)\). Adding the four layers with \(|j|=1,2\)
and the tail in~(A.1d) proves~(A.1b).

It remains to take the planar limit of \(D_a\). In the six-dimensional Riemann sum the cell
volume is \(a^6\), and \(a^6a^{-3/4}=s^3\) supplies the normalization for the two- and
four-spin factors together. Park's full-plane free-branch theorem~\cite[Theorem~1]{Park}
gives their pointwise limits at distinct marks in the convention of Section~2. The two
trees above also dominate cells with coincident lattice marks. For each tree, the scaled
two-point factors on rounded cells are bounded by a common kernel of the physical
displacement. One can take \(c_x|w|^{-1/4}\) for \(|w|\le1\) and \(c_xe^{-c'_x|w|}\) for
\(|w|>1\), from the planar envelope at the start of Section~6~\cite[equation~(8.6)]{DM} and
\(G\le1\) within distance \(O(a)\). Each product of three kernels is integrable in the
three independent tree displacements. The continuum collision sets have measure zero.
Dominated convergence gives \(D_a\to D_x\) in~(A.1a), and the tree sums give
\(0\le D_x\le2C_x^3\).

For strict positivity, \(C_x>0\) gives a \(w_0\ne0\) with \(g_x(w_0)>0\). The planar
exponential bound gives \(g_x(3^j w_0)\to0\) as \(j\to\infty\). Thus \(g_x(w)>g_x(3w)\) for
some \(w=3^j w_0\). At distinct marks the lattice Griffiths inequality passes to the limit
as \(S_{4,x}(0,z,u,v)\ge g_x(u)g_x(z-v)\). At \((z,u,v)=(3w,w,2w)\), evenness of \(g_x\)
therefore bounds the integrand of~(A.1a) below by
\[
  g_x(w)^2\,[g_x(w)-g_x(3w)]>0 .
\]
The lower bound as a function of \((z,u,v)\) uses only two-point functions. Their
continuity off the diagonal gives a positive lower bound on a neighbourhood of this
configuration of four distinct marks. The integrand is nonnegative everywhere off the
diagonals by the other Griffiths pairing \((0,z),(u,v)\), so \(D_x>0\). Finally (A.1b),
\(C_a\to C_x\), and \(\lambda L_\lambda^2\to0\) give (A.1c).

\subsection*{Joint convergence on compact disordered sets}
\addcontentsline{toc}{subsection}{Joint convergence on compact disordered sets}

For \(x<0\), write \(d=|x|\). Equation~(1), including its same-temperature background,
gives the exact identity
\[
  P_a(x,\lambda,y)=d^2P_{da}(-1,\lambda d^{-7/4}, y d^{-15/8}).
\]
The strict condition is unchanged because \(C_x=d^{-7/4}C_{-1}\). At \(x=-1\), consider
\([0,\lambda_0]\times[-Y,Y]\) and choose \(\lambda_1\) strictly between \(\lambda_0\) and
\((2C_{-1})^{-1}\). Theorem~2 bounds the family \(P_a(-1,\lambda_1,Y+1)\) at small mesh.
GKS and spin flip make \(P_a\) nondecreasing in \(\lambda\) and \(|y|\), with
\(P_a(-1,0,0)=0\). Convex secants therefore bound the slopes on the rectangle by the value
at this larger corner divided by the respective gaps \(\lambda_1-\lambda_0\) and 1.
Equicontinuity and pointwise convergence give uniform convergence, including the edge
\(\lambda=0\). The exact identity now gives joint compact convergence on \(\mathcal U\) and
\(\Psi(x,\lambda,y)=d^2\Psi(-1,\lambda d^{-7/4},y d^{-15/8})\). The normalized slice is
locally Lipschitz by the same secants, giving the claim for \(\Psi\).

For (5a) let \(q_B=a^{7/4}\langle S_B^2\rangle^f/|B|\), \(v_B=a^2|B|\). In (18), use
\(\log(1+w)\ge w-w^2/2\) and the overlap bound after~(17a). This gives
\[
  0\le X_a-2F_a(y)/y^2
    \le D_1(L^{-1}+h^{-1})+\tfrac14 y^2v_B X_a^2.
\]
For \(0<|y|\le1\) choose \(L=|y|^{-1/2},\ h=\lceil L\rceil\), so \(v_B\le2L^3\). GHS and
spin flip give \(0\le F_{a,\Lambda}''\le X_a\) on the whole real axis in finite free boxes.
Thus both \(F_a\) and \(R_a=X_a y^2/2-F_a\) are even and convex in the thermodynamic limit,
and \(F'_a\) is Lipschitz with constant \(X_a\). For \(0<y\le1/2\) use
\(0\le R_a'(y)\le R_a(2y)/y\) to obtain the second estimate in~(5a), then reflect to
negative fields.

For compact-uniform constants in~(17a) cover an allowed parameter compact by finitely many
rectangles whose largest \(x,\lambda\) still obey the strict criterion. GKS bounds the
two-point function throughout each rectangle by its value at that corner. This gives
uniform \(D_1\) and \(X_a\) in~(5a). At fixed nonzero \(y\), the first quotient converges
locally uniformly in \((x,\lambda)\), and its distance to \(X_a\) is uniformly
\(O(|y|^{1/2})\). Sending \(y\) to zero proves compact convergence of \(X_a\). Finally, on
a slightly larger field interval both \(P_a\) and \(\Psi\) have field derivatives with the
same Lipschitz bound. Approximate a derivative by a real secant at a fixed step, pass to
the uniform pressure limit, then let the step vanish. This proves the uniform
field-derivative assertion, including at zero.

\subsection*{Differential susceptibility through zero field}
\addcontentsline{toc}{subsection}{Differential susceptibility through zero field}

\medskip
\noindent\textbf{Proof of Corollary~2.2.}
Fix \(E\) as in the statement. Write \(G=G_{3,a}\), \(\chi=\sum_rG(r)\). By (17a) and the
compactness argument above there are common \(\theta,\gamma,M>0\) such that
\(a^{7/4}\sum_{r=(z,j)}e^{\theta|az|_\infty+\gamma|j|}G(r)\le M\) for all sufficiently
small \(a\). For \(H=ya^{15/8}>0\), apply a field on a finite set \(B\) containing the
origin. Put \(S_B=\sum_{v\in B}\sigma_v\). Then
\[
  \frac{m(H)}{H}
  \ge \frac{\langle\sigma_0 e^{HS_B}\rangle_0^f}{H\langle e^{HS_B}\rangle_0^f}
  \ge \Big(\sum_{v\in B}G(v)\Big)\exp[-H^2|B|\chi/2].
  \tag{21}
\]
For the first inequality, put \(B\) inside a free cube \(D\). Each interior translate of
\(D\) in a larger free cube has central uniform-field magnetization at least that of \(D\)
with field \(H{\bf1}_B\), by GKS. Average over all sites, take the larger-cube limit, then
increase \(D\). The boundary fraction vanishes, the pressure is differentiable, and the
tilt on \(B\) has finite support. For the second inequality, the exponential numerator has
linear coefficient \(\sum_{v\in B}G(v)\) and nonnegative higher coefficients by spin flip
and GKS. Nonuniform-field GHS~\cite[Theorem~1.5]{CGN_GHS} gives
\((\log\langle e^{uS_B}\rangle_0^f)''\le |B|\chi\) for \(u\ge0\), first in free cubes and
then by the finite-support limit. Integrate twice from zero.

Use \(B=\{(z,j):|az|_\infty\le R,\ |j|\le R\}\), \(R\ge1,\ a\le1\). Its missing scaled
two-point mass is at most \(Me^{-\kappa R}\), \(\kappa=\min(\theta,\gamma)\), and
\(a^2|B|\le27R^3\). Equation~(21), \(1-e^{-u}\le u\) and \(X_a\le M\) give
\[
  0\le X_a-F_a'(y)/y\le M e^{-\kappa R}+\tfrac{27}{2}M^2 y^2R^3 .
\]
Choose \(R=\max(1,2\kappa^{-1}\log(1/|y|))\). The same radius bounds the error for every
\(0<v\le |y|\), which gives the pressure quotient in~(5b) by integration. GHS makes
\(F'_a\) concave on the positive axis, and Lee--Yang gives existence of \(F_a''(y)\) there.
Hence \([F'_a(2y)-F'_a(y)]/y\le F_a''(y)\le X_a\). Using \(F'_a(y)\le yX_a\) bounds
\(X_a-F_a''(y)\) by \(2[X_a-F'_a(2y)/(2y)]\). Spin flip covers negative fields. The first
quotient gives the ordinary second derivative \(F_a''(0)=X_a\).

For \(0<\delta\le |y|\le Y\), the thermodynamic \(F_a\) have uniformly bounded third
derivatives. On a complex disc about a positive real field with radius smaller than its
center, the finite-volume partition-function ratio is zero-free by Lee--Yang~\cite{LY}. Its
logarithm divided by \(a^2|\Lambda|\) is chosen real on the positive axis. Its real part is
bounded above by the real increment at \(\operatorname{Re}y\), at most
\(M(\operatorname{Re}y)^2/2\) by GHS. Its center value is nonnegative. Borel--Carathéodory
bounds its modulus on a smaller disc. Real thermodynamic convergence and normal families
give convergence on these discs at fixed mesh~\cite[Proposition~7 and Section~4]{FR}.
Cauchy's estimate on a finite cover of the interval supplies the uniform third-derivative
bound, and reflection covers negative fields. A centered second difference with step \(s\)
thus approximates \(F_a''\) with uniform error \(O_{\delta,Y,E}(|s|)\). Corollary~2.1 gives
convergence of the real pressures, hence of the differences for fixed \(s\). Sending
\(s\to0\) identifies their uniform limit with \(\partial_y^2\Psi\), by integrating twice.
On \(|y|<\delta\), (5b) and compact-uniform convergence of \(X_a\) give the result through
zero upon sending \(\delta\downarrow0\). The approximating real differences are jointly
continuous in the parameters, so the limiting susceptibility is jointly continuous.

At fixed mesh this curvature equals \(a^{7/4}\sum_r\langle\sigma_0;\sigma_r\rangle_H^f\),
with the semicolon denoting covariance. Indeed, the finite-box second derivative is the
scaled variance per site. Each summand is between zero and \(G(r)\) by FKG, GHS and spin
flip. For fixed displacement, the one- and two-spin expectations converge in the interior
by GKS comparison with nested free boxes. The boundary fraction vanishes, and \(G\) is
summable. The finite-box derivatives converge by the preceding holomorphic argument at
\(H\ne0\), while at zero the sum is \(X_a\).

\subsection*{Proof of Theorem~2.3}
\addcontentsline{toc}{subsection}{Proof of Theorem~2.3}

The estimate that supplies a uniform secant beyond \(\lambda_b(x)\) is
\[
  \begin{aligned}
    &0\le p(K,t,H)-p(K,0,0)\le c\big(t^{8/7}+|H|^{16/15}\big)\\
    &\qquad (0\le K\le K_{\rm sq},\ t\ge0,\ t,|H|\text{ sufficiently small}).
  \end{aligned}
  \tag{22}
\]
We prove it on free boxes using only their uncoupled, zero-field reference planes. Jensen's
inequality gives the lower bound.

Let \(W\) be an \(n\times n\) square, \(d_i\) the maximum-norm distance of a vertex \(i\)
to its exterior, and \(Q(i,j)\) its critical Ising two-point function with all neighbouring
exterior spins pinned plus. The planar input is the \textbf{discrete, critical,
square-lattice FK-Ising} estimate of Duminil-Copin, Hongler and Nolin~\cite[Lemma~5.4 and
equation~(41)]{DHN}. In a square of radius \(m\), the probability of connecting its centre
to its boundary is at most \(c(1+m)^{-1/8}\), uniformly in \(m\) and the boundary wiring.
We use the wired instance, which equals the plus-boundary centre magnetization up to the
single lattice spacing in the boundary convention. Spin monotonicity and spin flip then
bound the absolute centre mean for any exterior signs. Around \(i,j\) take nonadjacent
squares of radii at most one fourth of \(\min(d_i,r),\min(d_j,r)\), where
\(r=|i-j|_\infty\). Conditional independence of their interiors and the one-arm bound give
\[
  Q(i,j)^2\le c\big[(1+d_i)^{-1/4}+(1+r)^{-1/4}\big]
                  \big[(1+d_j)^{-1/4}+(1+r)^{-1/4}\big].
\]
At bounded radii use the single-spin bound 1, which also covers \(i=j\). Each boundary
distance occurs \(O(n)\) times, and at most \(O(1+r)\) vertices lie at distance \(r\) from
a fixed vertex. Thus \(\sum_i(1+d_i)^{-1/4}=O(n^{7/4})\), and the sums in \(j\) of
\((1+r)^{-1/4}\), \((1+r)^{-1/2}\) are respectively \(O(n^{7/4}),O(n^{3/2})\). Expanding
the product and applying Cauchy--Schwarz gives
\[
  S_n=\sum_{i,j}Q(i,j)^2\le c_0 n^{7/2},\qquad
  T_n=\sum_{i,j}Q(i,j)\le n^2\sqrt{S_n}\le c_1 n^{15/4}.
  \tag{23}
\]

A conditional tile can have different prescribed signs \(\xi\) around its boundary. For
every spin product \(\sigma_A\),
\(\lvert\langle\sigma_A\rangle_{K,\xi}\rvert\le\langle\sigma_A\rangle_{K_{\rm sq},+}\).
In the Edwards--Sokal representation~\cite{ES} with all pins plus, each component disjoint
from them has weight 2. Changing their prescribed signs conditions that same edge law on
the decreasing event that no physical open path joins opposite signs. The event that every
unpinned component contains an even number of marks of \(A\) is increasing. Its indicator
gives the conditional product for plus pins and bounds the product modulus after averaging
over the independent signs of the unpinned components for arbitrary pins. The wired FK law
is positively associated~\cite{DHN}. Hence conditioning on the decreasing event can only
lower the probability of the parity event. Griffiths' inequality then raises \(K\) to
\(K_{\rm sq}\), including any initially missing exterior edges.

Tie the plus pins to a single ghost spin and randomize its sign. The resulting zero-field
model has the same even moments. The pairing bound used in~(20)~\cite[Lemma~2.5]{DT} thus
applies to these moments with \(Q\), including repeated marks. For conditionally
independent tiles with spins \(\sigma,\tau\), put \(V_W=\sum_i\sigma_i\tau_i\) and
\(M_W=\sum_i\sigma_i\). The inequality \(e^u\le2\cosh u\) reduces both upper estimates to
even moments. At order \(2k\) for \(V_W\), the two moments at the prescribed boundaries are
bounded in modulus by the square of the plus pairing sum. Cauchy--Schwarz over the pairings
as in~(20) bounds the integrated moment by \(((2k-1)!!)^2S_n^k\). One pairing sum for
\(M_W\) gives \((2k-1)!!T_n^k\). Therefore for all prescribed exteriors,
\[
  \mathbb E e^{bV_W}\le2(1-b^2 S_n)^{-1/2}\quad(b^2S_n<1),\qquad
  \mathbb E e^{bM_W}\le2e^{b^2T_n/2}.
  \tag{24}
\]

In the decoupled reference measure, Cauchy--Schwarz on \(e^{tV+HM}\) gives half the pure
log moments at \(2t,2H\). For the former, apply Cauchy--Schwarz again to the even and odd
interfaces. The interfaces within each class use disjoint planes. The resulting bound for
the original log moment is one fourth the sum of two-plane log moments at \(4t\) over
interfaces, plus one half the sum of single-plane field log moments at \(2H\). Tile the
first set of planes with sides \(n_t=\lfloor c_t t^{-4/7}\rfloor\) and the second with
\(n_H=\lfloor c_H |H|^{-8/15}\rfloor\), omitting a zero source. Choose the constants small
enough that \((4t)^2 S_{n_t}\le1/2\) and \((2H)^2 T_{n_H}\le1\). Conditional on the
exterior of one tile in the relevant plane or pair of planes, all the other tile factors of
that moment are measurable. Iterating (24) bounds each log moment by its number of tiles
times \(\log(2\sqrt2)\) or \(\log(2e^{1/2})\), respectively. At fixed couplings take free
boxes with horizontal sizes divisible by both relevant side lengths, then increase all
three dimensions. The resulting pressure difference is at most
\(\log(2\sqrt2)/(4n_t^2)+\log(2e^{1/2})/(2n_H^2)\), which proves~(22).

Consequently \(0\le P_a(x,\lambda,y)\le c(\lambda^{8/7}+|y|^{16/15})\) for \(x\le0\) at all
sufficiently small meshes on compact parameter sets. First fix \(x=-1\). Convexity in
\((\lambda,y)\) bounds slopes on \(0\le\lambda\le L,\ |y|\le Y\) by secants to
\(\lambda=L+1\) and to \(y=\pm(Y+1)\). At \(\lambda=0\) the one-sided lower slope is
nonnegative by ferromagnetic monotonicity, including negative fields by spin flip. These
secants are uniformly bounded by~(22), including to the right of \(\lambda_b(-1)\).
Theorem~2 gives pointwise convergence on the open side. For each \(\epsilon>0\) small
enough, compare the pressure at \(\lambda_b(-1)\) with that at \(\lambda_b(-1)-\epsilon\).
Its upper and lower mesh limits differ by at most \(2D_{L,Y}\epsilon\). Letting
\(\epsilon\downarrow0\) gives a unique boundary value, and finite nets give compact-uniform
convergence through that boundary. The same Lipschitz bounds apply to sequences arriving
from larger \(\lambda\). For other \(x<0\) use the exact lattice identity
\(P_a(x,\lambda,y)=d^2P_{da}(-1,d^{-7/4}\lambda,d^{-15/8}y)\) with \(d=|x|\). Since
\(C_x=d^{-7/4}C_{-1}\), it carries the boundary to \(\lambda_b(-1)\). On compacts in
\(\mathcal D\), \(d\) is bounded above and away from zero. This proves the stated joint
convergence, relative local Lipschitz continuity, and homogeneity (2). At fixed \(x\) the
real limit inherits convexity in \((\lambda,y)\) and spin-flip symmetry.

For each real \(x,\lambda\) in the theorem, Lee--Yang~\cite{LY} excludes finite-volume
field zeros on \(\operatorname{Re}y>0\). Choose the logarithm real on the positive axis.
Its real part is bounded by the normalized real pressure at \(\operatorname{Re}y\) by the
partition-function triangle inequality. At each fixed mesh, volume-uniform real-axis
bounds, Borel--Carathéodory on discs about a positive real centre, and real thermodynamic
convergence give a holomorphic pressure on that half-plane~\cite[Proposition~7 and
Section~4]{FR}. It inherits the same real-part bound. Now (22) bounds the real parts of
\(P_{a_n}(x_n,\lambda_n,\cdot)\) on each such disc, uniformly even for sequences
approaching the boundary from outside. Its centre values are real, nonnegative and bounded.
Borel--Carathéodory gives local boundedness in the complex field. Real-interval convergence
and Vitali's theorem then give locally uniform complex-field convergence and a holomorphic
limit. Cauchy's formula gives the derivative assertions, and spin flip gives the other
half-plane. Applying this argument to arbitrary converging real parameter sequences gives
compact uniformity also in \((x,\lambda)\) away from zero field.

Finally the background in~(1) varies with \(x\). Theorem~2 and field symmetry give
\(\Psi(x,0,y)=C_{-1}|x|^{-7/4}y^2/2+o_x(y^2)\). Take \((x,\lambda,y)=(-1,0,\epsilon)\) and
\((-3,0,3^{7/4}\epsilon)\). At their midpoint the field is \(m\epsilon\), where
\(m=(1+3^{7/4})/2>2^{7/4}\) by strict convexity of \(u^{7/4}\) for positive \(u\). The
midpoint pressure minus the average of the two endpoint pressures is
\[
  \tfrac12 C_{-1}m\big(2^{-7/4}m-1\big)\epsilon^2+o(\epsilon^2)>0
\]
for small nonzero \(\epsilon\). This establishes the claimed failure of convexity when
temperature is varied jointly with the field.

\subsection*{Proof of Theorem~2.4}
\addcontentsline{toc}{subsection}{Proof of Theorem~2.4}

Let \(q_x\) be minus the truncated four-spin function of the disordered continuum plane, so
\(q_x=\sum_{\pi}g_x(i-j)g_x(k-l)-S_{4,x}\), where \(\pi\) runs over the three pairings. At
four distinct points Aizenman's zero-field current identity~\cite[Theorem~5.4 and
equation~(5.13)]{Aizenman} gives
\[
  0\le q_x(1,2,3,4)\le2g_x(1-2)g_x(3-4).
\]
In the finite-graph identity the ratio to the indicated product is twice a connection
probability in two currents. Taking first the infinite free-plane limit of the inequality
and then the separated-point scaling limit~\cite[Theorem~1]{Park} gives its continuum form.
The two tree integrals used in~(A.1f) imply
\[
  \Delta_x:=2C_x^3-D_x=\int g_x(u-v)\,q_x(0,z,u,v)\,d^2z\,d^2u\,d^2v .
  \tag{27}
\]

Choose a bounded physical square \(W\) large enough that
\(v=\int_{W^2}g_x(w_1-w_2)\,dw_1dw_2>0\), possible since \(C_x>0\). Set
\(k=\int_{W^4}q_x\). For \(T_a=a^{15/8}\sum_{i\in W_a}\sigma_i\), where \(W_a\) is its
lattice square, the variance tends to \(v\) and minus the fourth cumulant tends to \(k\).
Indeed, disjoint paired two-point factors dominate the scaled fourth moment and its
subtracted pairings on these bounded windows. After rounding the marks, each factor has the
integrable envelope \(c_W|w_i-w_j|^{-1/4}\), including cells with coincident lattice marks.
Dominated convergence and the planar limits then apply.

For a nonnegatively weighted spin sum \(T\) in any finite zero-field Ising graph the
Lee--Yang moment generating function~\cite[Proposition~2, equations~(2.1)--(2.2)]{Newman}
factors as \(\exp(by^2)\prod_j(1+y^2/\alpha_j^2)\), with real \(\alpha_j>0\) and
\(\sum_j\alpha_j^{-2}<\infty\). Weights zero outside the square are allowed by sending
positive exterior fields to zero in the multivariate theorem~\cite[Theorem~1]{FR} and using
Hurwitz and positivity on the real axis. The inequalities \(0\le u-\log(1+u)\le u^2/2\) for
\(u\ge0\) and the coefficients of the logarithm at zero give
\[
  0\le \tfrac12{\rm Var}(T)y^2-\log\mathbb E e^{yT}
       \le(-\kappa_4(T))y^4/24 .
  \tag{28}
\]
Apply (28) to \(T_a\), taking its containing free box to infinity first at fixed \(a\). For
\(y>0\), positive association of the field exponentials on translates of \(W_a\) bounds
\(\log\mathbb E e^{yT_a}\le a^2|W_a|P_a(x,0,y)\). To see this, tile an increasing square by
these translates. Its log moment per site tends to the uniform-field pressure increment at
the same coupling, since crossing bonds in the numerator and denominator cost only a
surface term at this fixed mesh. Thus (22) and~(28) imply
\(ky^4/24\ge vy^2/2-c|W|y^{16/15}\) for every fixed \(y>0\), where \(|W|\) is physical
area. A sufficiently large fixed \(y\) gives \(k>0\). Now apply Cauchy--Schwarz to
\(k=\int_{W^4}q_x\) with the weight \(g_{34}=g_x(w_3-w_4)\). By the current bound
\(q_x/g_{34}\le2g_x(w_1-w_2)\), with the ratio set to zero on its zero set. Translating the
first mark in~(27) gives \(\int_{W^4}g_{34}q_x\le|W|\Delta_x\), so
\(k^2\le2|W|^3v\Delta_x\). In particular \(\Delta_x>0\), proving the strict upper bound in
Proposition~A.1.

At \(x=-1\), Proposition~A.1 now gives
\(C/(1-2\lambda C)-\mathcal X(-1,\lambda)=\Delta_{-1}\lambda^2+o(\lambda^2)\). At a
sufficiently small fixed \(\ell>0\), this is positive. With \(X=\mathcal X(-1,\ell)\) we
obtain~(25). To use it in the lattice, start (16) at the actual coupling
\(t=\ell a^{7/4}\). Let \(G_{\ell,a}\) be the infinite-stack free correlation at that
coupling. Finite free boxes have their initial matrices bounded entrywise by this kernel.
For an increment \(u a^{7/4}\), \(u\ge0\), the positive comparison used for~(17) now
majorizes the full kernel by
\(\sum_{n\ge0}(ua^{7/4})^nG_{\ell,a}(A G_{\ell,a})^n\), with \(A\) the sum of the two unit
vertical shifts. The finite-box comparison applies before the volume limit.

Let \(w_0(z,j)=\exp(\theta_0|az|_\infty+\gamma_0|j|)\), with common positive weights
from~(17a) and the squared-kernel bound in the proof of~(17b) at \(\ell\). Thus
\(a^{7/4}\|w_0G_{\ell,a}\|_1\) and \(a^{3/4}\|w_0G_{\ell,a}\|_2\) are uniformly bounded,
while \(a^{7/4}\|G_{\ell,a}\|_1\to X\). For \(2uX<1\) choose \(w=w_0^\delta\), with
\(0<\delta\le1\) sufficiently small. The inequality \(w_0^\delta-1\le \delta(w_0-1)\)
ensures that \(2ue^{\delta\gamma_0}a^{7/4}\|wG_{\ell,a}\|_1\) is uniformly less than 1 at
small mesh. Submultiplicativity of \(w\), Young's inequality, and the factors
\(e^{\delta\gamma_0}\) from the vertical shifts give, for \(j=1,2\),
\[
  \|wG_{\ell+u,a}\|_j\le
  \frac{\|wG_{\ell,a}\|_j}
       {1-2ue^{\delta\gamma_0}a^{7/4}\|wG_{\ell,a}\|_1}.
  \tag{29}
\]
In particular we have the two uniform weighted norms needed for~(17b), including the square
norm for the zero-field bond comparison. Choosing one larger interior \(\ell+u\) and
decreasing the coupling by Griffiths' inequality makes these bounds common on each compact
subset of \([0,L_*)\).

For convergence of each fixed patch at a coupling beyond the old determinant bound, retain
the convergence in law from~(9) for the uncoupled planar reference. Obtain uniform
integrability using~(24). In the \(p\)-th moment of the exponential of the patch source,
fix \(p>1\), separate field and overlap by Cauchy--Schwarz and split even and odd
interfaces. At fixed patch width, height and couplings, cover each horizontal window with a
bounded number of tiles of side \(\lfloor c/a\rfloor\). Take \(c>0\) small enough
for~(23)--(24) at \(4p\lambda a^{7/4}\) and \(2p|y|a^{15/8}\). The same conditional
estimates apply to partial tiles by restricting the sums over insertion marks. Iterating
over the tiles bounds all these \(p\)-th moments, with constants independent of \(a\). Thus
the log moments converge. Equation~(17b) gives the pressure limit, and~(18) identifies the
limiting magnetic susceptibility. The original proofs of~(5a), (5b) and differential
susceptibility convergence use the weighted mass bound now provided by~(29), along with GHS
and the Lee--Yang argument away from zero field. The unweighted choice in~(29) gives the
stated upper bound \(X/[1-2(\lambda-\ell)X]\). The exact mesh substitution with \(d=|x|\)
transfers the construction and compact-uniform estimates to \(2\lambda C_x<r_\chi\). At
equality, the convex secants from~(22) extend the pressure and the nonzero-field
derivatives by the proof of Theorem~2.3.

Finally, for each fixed \(\lambda<L_*\) and all sufficiently small \(a>0\), the physical
susceptibility \(\chi_f\) is finite at \(K=K_{\rm sq}-a,\ t=\lambda a^{7/4}\). Free-box GHS
bounds the uniform-field pressure increment by \(\chi_fH^2/2\), while the tangent in
plus-boundary boxes gives a lower bound \(Hm_+\) for \(H>0\). Each finite plus-box
zero-field magnetization dominates the infinite plus-state value, and the two boundary
pressures agree after taking the volume limit. Letting \(H\downarrow0\) gives \(m_+=0\).
Monotonicity in the vertical coupling yields \(t_c(K)\ge\lambda a^{7/4}\). Use
\(a^{7/4}\chi_2(K)\to C\) and \(\tanh(\lambda a^{7/4})/a^{7/4}\to\lambda\), then take
\(\lambda\uparrow L_*\), proving (26).

\section{Scope}

The scaling path starts at decoupled square critical layers. Equation~(15) is a
representation by bounded planar observation windows with horizontal and vertical
truncation errors. Locating the boundary of spontaneous magnetization in the coupled
system, determining the true endpoint of finite scaled susceptibility and its behaviour
there, and recovering the all-temperature free energy of the isotropic three-dimensional
lattice require further results. In particular, uniform convergence of convex pressures to
a cusp does not by itself give a positive zero-field lattice magnetization. The implication
can fail even for smooth convex approximants, as \(\sqrt{y^2+\epsilon^2}-\epsilon\to|y|\)
illustrates.

The closest historical comparators include the scaling hypothesis and decoupling identities
in Section~1. Theorems~2.3 and 2.4 separate the continuation of the pressure from the
stronger estimates needed to continue its curvature at zero field.

The proposed full-range construction uses (9)--(15). Theorem~2 uses the disordered-region
patch estimate (17b). The susceptibility comparison and its uniform remainder
use~(16)--(20).

\pdfbookmark[1]{Supplement: cubic pressure response}{supplement}
\section*{Supplement. Cubic pressure response\texorpdfstring{\\}{ }of ordered square layers at zero field}

\noindent\textbf{Proposition~B.}
Take \(K_x=K_y=K_{\rm sq}+a\), \(s=\lambda a^{7/4}\), and external field zero. Extend
\(P_a(1,\lambda,0)\) evenly to negative \(\lambda\) by flipping alternating layers. Let
\(m_a\) denote the spontaneous magnetization of a single infinite plus plane. Let
\(c_2(K)\) and \(c_3(K)\) be the coefficients of \(s^2\) and \(|s|^3\) in the one-sided
expansion of \(p(K,s,0)\) at fixed \(K=K_{\rm sq}+a\), using the thermodynamic pressure
in~(1). Set
\[
  B_a=a^{-1/4}m_a^2,\qquad S_a=2a^{3/2}c_2(K),\qquad D_a=a^{13/4}c_3(K).
\]
There are \(a_0,C>0\) and \(0<\lambda_0<1/2\) such that for every
\(0<a<a_0,\ 0<|\lambda|<\lambda_0\),
\[
  \left|P_a(1,\lambda,0)-B_a|\lambda|-\tfrac12S_a\lambda^2-D_a|\lambda|^3\right|
  \le C|\lambda|^4(1+\log(1/|\lambda|))^6.
  \tag{B1}
\]
The coefficients converge to \(B=2^{7/8},S_+>0,I_3\), respectively. In particular, after
subtracting \(B_a|\lambda|+S_a\lambda^2/2\) at the \textbf{same mesh}, division by
\(|\lambda|^3\) gives \(I_3\) in the joint limit at any relative speeds. The
fixed-\(\lambda\) scaling pressure on this zero-field slice exists. Since
\(P_a(x,\lambda,0)=x^2P_{xa}(1,\lambda x^{-7/4},0)\), for each fixed \(x>0\),
\[
  \begin{aligned}
    \Psi(x,\lambda,0) &= B x^{1/4}|\lambda|+\tfrac12 S_+ x^{-3/2}\lambda^2
                         + I_3 x^{-13/4}|\lambda|^3\\
        &\quad +O_x\!\left(|\lambda|^4(1+\log(1/|\lambda|))^6\right)
              \quad(\lambda\to0).
  \end{aligned}
  \tag{B2}
\]
This statement concerns the free energy along the square-lattice thermal path at \(y=0\).
The ordered regime at nonzero \(y\) remains part of Conditional Theorem~1.

\smallskip
\noindent\textit{Coefficient and proof.}
Let \(M=2^{7/16}\). Write \(c(u)\) and \(\tau(u,v)\) for the limits of
\(a^{-1/4}\langle\sigma_0;\sigma_{[u/a]}\rangle_+\) and
\(a^{-3/8}\langle\sigma_0;\sigma_{[u/a]};\sigma_{[v/a]}\rangle_+\), at separated marks,
with semicolons denoting connected correlations. Put \(J=\int_{\mathbb R^2}c(u)\,du\). The
known quadratic coefficient and the cubic coefficient are
\[
  \begin{aligned}
    S_+ &= \int_{\mathbb R^2}(c(u)^2+4Bc(u))\,du,\\
    I_3 &= 4M^2J^2\\
        &\quad +\int_{\mathbb R^2\times\mathbb R^2}
          \left[\tfrac43M^3\tau(u,v)+2Mc(u)\tau(u,v)+\tfrac16\tau(u,v)^2\right]\,du\,dv .
  \end{aligned}
  \tag{B3}
\]
The integrals are absolutely convergent. In an ordered plane, GHS and GKS bound its third
spin cumulant \(T_{ijk}\) by \(0\le-T_{ijk}\le m_a(C_{ki}+C_{kj})\) for each choice of
\(k\), where \(C\) is the connected two-point function. Choosing a spin at distance at
least half the triple diameter from both companions gives exponential decay in that
diameter at physical distances larger than one. The short-distance bound for the scaled
third cumulant is \(C(a+{\rm diam})^{-1/4}\). Park's full-plane positive-boundary
theorem~\cite[Theorem~1]{Park} covers the three separated marks. Summing the three
connected interface placements with multiplicities \(1,6,6\) and applying dominated
convergence gives~(B3). Cancellation among its terms leaves the sign and nonvanishing of
\(I_3\) undetermined.

To obtain the uniform remainder, bound the bulk excess pressure from above by the six-layer
periodic excess pressure using the positive transfer spectrum. Pin only the horizontal
exterior of a square of radius \(R\) in the upper comparison, and retain the five
interfaces nearest the root inside that square in the lower comparison. Each connected
triple of interfaces lifts uniquely from the six-cycle to the infinite stack. On each
central unit square a monotone coupling bounds the \(L^2\) difference of the two overlap
observables by \(Ce^{-cR}\). This estimate combines the exponential interior magnetization
comparison with a dyadic sum of integrable near-diagonal two-point terms. Distant cumulants
also contribute \(O(e^{-c'R})\), using the bound on \(T_{ijk}\). Uniform exponential
moments of the unit-square overlaps control the integrated Taylor remainder by
\(C|\lambda|^4(1+R)^6\). Taking \(R\) proportional to \(1+\log(1/|\lambda|)\) gives~(B1)
for the pressure with the thermodynamic limit already taken. Equations~(B1) and~(B3) then
give (B2). The two independent finite enumerations verify the interface multiplicities,
nonuniform spin cumulants and the six-cycle coefficient at cubic order.

\medskip
\noindent\textbf{Corollary~B.1 (planar susceptibility criterion for the cubic coefficient).}
Under the hypotheses of Proposition~B, put \(h=-\tau\), \(H=\iint h\), and \(v_3=MH/J^2\).
Then
\[
  -\frac43v_3\ \le\ \frac{I_3}{M^2J^2}\ \le\ 4-\frac43v_3.
  \tag{B4}
\]
Moreover \(v_3\ge3\) implies \(I_3<0\).

\smallskip
\noindent\textit{Proof.}
For the three planar marks \(0,u,v\) write \(c_{ij}=c(x_j-x_i)\), \(Q=\iint c_{12}h\), and
\(V=\iint h^2\). GHS and GKS give \(0\le h\le M(c_{13}+c_{23})\). Multiplication by
\(c_{12}\) and by \(h\), followed by integration, gives \(Q\le2MJ^2\) and \(V\le2MQ\). Here
translation and permutation of the marks identify the three integrals of \(c_{ij}h\), and
each product of two distinct pair covariances integrates to \(J^2\). Substitution in~(B3)
proves~(B4) and improves its upper endpoint by \(5Q/(3MJ^2)\). At \(v_3=3\), \(H>0\)
implies \(V>0\) and hence \(Q>0\).

\smallskip
\noindent\textit{Relation to earlier work.}
Harbus, Hankey, Stanley and Chang~\cite{HHSC1973} proposed the scaling weights for
interacting Ising planes. Pelissetto and Vicari~\cite[equations~(16)--(17), (22) and
footnote~2]{PV} defined the planar ratio in~(B4) as the ordered critical limit of
\(-m\chi_{3,+}/\chi_+^2\), with the susceptibilities given by sums of connected
correlations. Their low-temperature series analysis gave \(33.011(6)\). They estimated its
uncertainty from the spread of extrapolants. A one-sided proof of \(v_3\ge3\) for the
square plane remains open in this analysis.

\section*{Supplementary files}
\addcontentsline{toc}{section}{Supplementary files}

The magnetic-response program checks four finite open stacks, the one-plane cut inequality
for 36 endpoint pairs, and finite field variances at three positive fields. Separate
programs check 7,380 coarse/fine cluster sign comparisons, the block projection error in
two small planes, and 298 differential and 149 finite-increment matrix comparisons. A
separate enumeration of the mixed sources checks 15 periodic height inequalities, 2 joint
convexity inequalities and 9 cases of the pinned annular factorization and H{\"o}lder
bound. A fifth verifier checks 108 two-plane overlap moments through order twelve in 18
cases using exact rational arithmetic. A sixth verifier checks 1,068 field and bond
inequalities and 418 block overlap counts. These six programs ran successfully on 21
November 2026. A seventh enumerates all \(2^{14}\) configurations of a seven-layer open
stack and checks the first four endpoint layers and the quadratic coefficient. An eighth
checks 10,000 prescribed-boundary moment comparisons, twelve even source moments and the
interface factors on a three-layer stack. A ninth checks the four-point identity, the
Lee--Yang fourth-cumulant bound and the restarted finite-matrix comparison.

\clearpage
\begingroup
\fontsize{9.5}{11.1}\selectfont
\setlength{\tabcolsep}{4pt}
\begin{longtable}{@{}>{\raggedright\arraybackslash}p{.339\linewidth}>{\raggedright\arraybackslash}p{\dimexpr.661\linewidth-2\tabcolsep\relax}@{}}
\toprule
\textbf{File} & \textbf{Purpose} \\
\midrule
\endhead
\bottomrule
\endfoot
\texttt{field\_response.py} & Checks finite-stack field variances and the one-plane cut inequality. \\
\addlinespace[3pt]
\texttt{block\_projection.py} & Compares cluster signs and checks projection errors for small planar blocks. \\
\addlinespace[3pt]
\texttt{matrix\_comparison.py} & Tests differential and finite-increment matrix comparisons. \\
\addlinespace[3pt]
\texttt{mixed\_sources.py} & Checks periodic heights, joint convexity and the pinned annular factorization. \\
\addlinespace[3pt]
\texttt{overlap\_pairing.py} & Enumerates finite two-plane overlap moments with rational weights. \\
\addlinespace[3pt]
\texttt{patch\_comparison.py} & Tests field and bond comparisons and counts block overlaps. \\
\addlinespace[3pt]
\texttt{quadratic\_response.py} & Enumerates endpoint layers and the quadratic susceptibility coefficient. \\
\addlinespace[3pt]
\texttt{tile\_boundary.py} & Checks prescribed-boundary moments and finite-stack interface factors. \\
\addlinespace[3pt]
\texttt{strict\_response.py} & Tests the four-point identity, the fourth-cumulant bound and the restarted comparison. \\
\addlinespace[3pt]
\texttt{layer\_response.py} & Checks the centred cubic coefficient and the six-layer window. \\
\addlinespace[3pt]
\texttt{layer\_cumulants.py} & Independently enumerates finite-layer cumulants and six-cycle sums. \\
\addlinespace[3pt]
\texttt{cubic\_criterion.py} & Tests the planar sign criterion and the rational form-factor bound. \\
\addlinespace[3pt]
\texttt{window\_deficit.py} & Checks rational estimates for the local susceptibility deficit and its margin. \\
\addlinespace[3pt]
\texttt{layer\_series.py} & Provides finite-stack and transfer-matrix series routines for the cubic checks. \\
\addlinespace[3pt]
\texttt{bilayer\_states.py} & Provides planar spin states for the susceptibility matrix comparison. \\
\end{longtable}
\endgroup

\medskip
\noindent\textbf{Manuscript preparation.}
OpenAI Codex was used for editorial assistance with the abstract and
introduction, literature searches, \LaTeX{} typesetting and the preparation of
schematic figures.

\begingroup
\small
\raggedright
\renewcommand{\refname}{References}
\clearpage
\phantomsection\addcontentsline{toc}{section}{References}
\bibliographystyle{abbrv}
\bibliography{references}
\endgroup
\end{document}